\documentclass[10pt,twocolumn,aps,prd,preprintnumbers,showpacs,superscriptaddress,nofootinbib,amsmath,amssymb,floats,floatfix,showkeys,notitlepage,longbibliography]{revtex4-2}
\usepackage{orcidlink}
\usepackage{comment}
\usepackage{lipsum}
\usepackage{graphicx}
\usepackage{subfigure}
\usepackage{palatino}
\usepackage{sans}
\usepackage{hyperref}
\hypersetup{colorlinks=true,linkcolor=blue,urlcolor=blue,citecolor=blue}
\usepackage[toc,page]{appendix}
\usepackage[normalem]{ulem}
\usepackage{adjustbox}
\usepackage{latexsym}
\usepackage{amsmath}
\numberwithin{equation}{section}
\usepackage{amssymb}
\usepackage{amsfonts}
\usepackage{dcolumn}
\usepackage{bm}
\usepackage{tikz}
\usetikzlibrary{decorations.pathmorphing}
\usepackage{bigints}
\usepackage{array,tabularx,multirow,booktabs}
\usepackage[tracking=true]{microtype}
\usepackage{soul} 
\SetTracking{}{500}
\SetTracking{encoding={*}, shape=sc}{40}
\UseRawInputEncoding 
\allowdisplaybreaks
\usepackage[utf8]{inputenc}
\usepackage{xcolor} 

\begin{document} \sloppy

\title{Raychaudhuri dynamics and finite-cavity effects in horizon-brightened acceleration radiation}

\author{Nikko John Leo S. Lobos \orcidlink{0000-0001-6976-8462}}
\email{nslobos@ust.edu.ph}
\affiliation{Electronics Engineering Department, University of Santo Tomas, Espa\~na Boulevard, Sampaloc, Manila 1008, Philippines}

\author{Reggie C. Pantig \orcidlink{0000-0002-3101-8591}}
\email{rcpantig@mapua.edu.ph}
\affiliation{Physics Department, School of Foundational Studies and Education, Map\'ua University, 658 Muralla St., Intramuros, Manila 1002, Philippines.}

\begin{abstract}
In this paper, we examine radiation from freely falling two-level atoms near a Schwarzschild black hole by combining the timelike Raychaudhuri equation with atom-field transition amplitudes and finite cavity modes. For radial geodesics with different release energies, the atomic expansion and shear vary, yet the outgoing phase retains a common logarithmic coefficient fixed by surface gravity. In particular, an infall preparation can have zero expansion at the horizon without removing the leading thermal factor in the extended outgoing-wave approximation. We also derive the emission-to-absorption ratios and the corresponding near-stationary entropy increments, distinguishing finite-gap corrections from interaction-boundary effects. A linearized null Raychaudhuri analysis relates escaping photon energy to the difference in horizon area gains between otherwise identical infalls, rather than to an area increase caused by radiation. For a reduced scalar cavity, we derive special-function expressions with phase-error bounds for outgoing and reflecting modes under abrupt and smooth switching. An independent large-gap analysis on exact geodesics excludes a thermal rate-ratio limit at fixed exterior walls for all four profiles. The first finite-gap entropy correction also depends on the field's radial weight along the atom. A weak output-channel model determines the escape power, whereas an entropy flux requires additional information about the output state. These results identify the conditions under which the Schwarzschild thermal entropy coefficient remains applicable.
\end{abstract}


\maketitle

\section{Introduction}\label{sec1}
The radiation registered by a localized quantum system near a black hole depends on its trajectory, the quantum state of the field, and the duration of their interaction. A freely falling atom is particularly instructive because its proper acceleration vanishes, even though its transition amplitudes can contain substantial contributions from outgoing field modes. The distinction between a local detector response and a particle flux defined by asymptotic observers is essential in curved-spacetime quantum theory. Studies of particle detectors in black-hole geometries have established that the response also depends on the state used to define the vacuum and on how the detector is operated \cite{Barbado:2016nfy,Ng:2021enc,Tjoa:2020eqh,Conroy:2021aow}.

Scully and collaborators formulated a quantum-optical model in which two-level atoms fall toward a Schwarzschild black hole through a cavity coupled to selected scalar-field modes \cite{Scully:2017utk}. In the outgoing-wave treatment, simultaneous excitation of a falling atom and emission of a field quantum can occur even when the atom follows a geodesic. A randomly injected dilute atomic beam then leads to a photon-number master equation and an entropy relation involving the Schwarzschild surface gravity. The emitted radiation resembles a thermal spectrum in an appropriate limit, but the preparation of the field and the excitation process differ from the usual account of Hawking radiation. Subsequent discussions of the quantum-optical mechanism and related acceleration-radiation processes have clarified the role of atom-field correlations and the physical interpretation of the emitted photons \cite{Fulling:2018lez,Ben-Benjamin:2019opz,Das:2022qpx}.

The near-horizon phase sampled by an infalling atom supplies an important link between the quantum-optical calculation and the geometry. Analyses based on near-horizon conformal quantum mechanics have investigated the scaling properties of the atomic response and the conditions under which a Planck-like spectral factor arises \cite{Camblong:2020pme,Azizi:2020gff}. A master-equation formulation and a corresponding thermodynamic treatment have further examined radiation production and entropy transfer for ensembles of atoms, including broader classes of initial atomic preparations \cite{Azizi:2021qcu,Azizi:2021yto}. These results motivate a careful distinction between the coefficient of the near-horizon logarithmic phase and corrections arising from the remaining part of the trajectory. They do not remove the need to specify where the atom begins interacting with a field mode or how that interaction ends.

Recent applications of the horizon-brightened acceleration-radiation (HBAR) framework have explored quantum-corrected and more general black-hole spacetimes. Such work includes analyses of the equivalence principle in quantum-corrected backgrounds, static spherical geometries, rotating and charged holes, braneworld configurations, and modified entropy relations \cite{Sen:2022tru,Sen:2022cdx,Sen:2023zfq,Das:2023rwg,Jana:2024fhx,Jana:2025hfl}. Investigations of derivative-coupled atoms and modified Schwarzschild geometries provide further examples in which the detector interaction or the background geometry changes the response \cite{Pantig:2025okn,Ovgun:2025isv}. Those variations are distinct from changing only the initial radial velocity of the atom while keeping the Schwarzschild metric fixed. Within a single background, the latter choice permits the effects of geodesic preparation and interaction boundaries to be examined separately.

A congruence of freely falling atoms offers a geometric description of that preparation. Its expansion measures the variation of an infinitesimal comoving volume, while its shear records the anisotropy of nearby geodesic motion. The Raychaudhuri equation relates these quantities to curvature and provides a covariant account of focusing \cite{Kar:2006ms}. The retarded-time phase of an outgoing field mode, however, follows from propagation along null directions. A timelike congruence can therefore help organize the relation between atomic motion and the sampled field frequency without, by itself, fixing a quantum vacuum or a radiative transition rate. For atoms released from different radii or arriving from infinity with different inward velocities, the conserved Killing energy provides a systematic parameter with which to compare these geometric and quantum descriptions.

The response of a particle detector cannot generally be inferred from the local value of an effective temperature alone. Computations for freely falling observers and detector trajectories in Schwarzschild spacetime reveal the importance of transient behavior, vacuum choice, and the sampling interval \cite{Barbado:2016nfy,Ng:2021enc,Preciado-Rivas:2024gzm}. A recent analysis of freely falling detectors emphasizes that switching effects can dominate the signal obtained over an accessible interval \cite{Shallue:2025zto}. Studies of derivative-coupled detectors and detectors following null paths further illustrate the separate roles of coupling prescriptions and trajectories in transition probabilities \cite{Juarez-Aubry:2014jba,Chakraborty:2019ltu}. Such findings are pertinent to the atomic-emission model, although results derived for the Unruh or Hartle-Hawking state cannot be transferred without qualification to the selected outgoing modes used in the Boulware-like preparation of horizon-brightened radiation.

A finite cavity adds another physical scale and introduces boundary-dependent mode structure. Reflecting walls form standing waves whose ingoing and outgoing components can interfere along a falling trajectory, whereas a directionally selected outgoing mode retains a different phase structure. Detector and cavity analyses show that boundaries, the detector's motion relative to them, and the coupling profile can all affect transition probabilities \cite{Tjoa:2018xre,Lopp:2018lxl,Kumawat:2024kul,Mukherjee:2022prn}. Even for a fixed trajectory, shortening the interaction or smoothing its entrance and exit can change the relative amplitudes for atomic excitation accompanied by emission and for excitation accompanied by absorption. It is consequently necessary to distinguish a near-horizon outgoing-wave reference calculation from an actual finite interaction with a reflecting mode.

The ratio of photon-emission and photon-absorption rates is also a statistical quantity with specific dynamical prerequisites. Photon-number probabilities generated by an incoherently injected atomic beam may approach a geometric stationary distribution when absorption dominates emission and other processes can be neglected. The resulting relation between an incremental field entropy and an incremental mode energy pertains to the internal field state. Open-system descriptions of qubits near black holes and studies of field-mediated detector correlations illustrate why state preparation, relaxation, and environmental coupling must be specified when interpreting a reduced subsystem's entropy \cite{Kaplanek:2020iay,Tjoa:2022oxv,Misra:2023lxt}. In a cavity with an output port, photon production inside the walls, steady internal occupation, and radiation escaping to infinity are not interchangeable observables.

A geometric entropy interpretation requires equal care. The congruence of falling atoms is timelike and does not coincide with the null generators of the event horizon. In an exactly stationary Schwarzschild spacetime the horizon generators have vanishing expansion, whereas a weak influx of matter produces a horizon-area response governed by the null focusing equation. Physical-process versions of the black-hole first law clarify how an absorbed energy flux enters the area change under appropriate perturbative conditions \cite{Rignon-Bret:2023lyn}. Recent work on information and area budgets in the quantum-optical radiation channel further underscores the need to specify which physical area difference is associated with radiation rather than identifying the energy of outgoing photons with energy deposited in the hole \cite{Maleki:2026ddz}. A comparison between infalls must therefore account for the energy actually crossing the horizon and for energy carried away or stored outside it.

Other recent quantum-optical studies connect black-hole radiation to entanglement generation, resonant field responses, and quasinormal-mode spectroscopy \cite{Misra:2023lxt,Ovgun:2025uep}. These developments broaden the range of observables accessible to atom-field models without eliminating the distinction between a mode-specific excitation probability and an asymptotic radiation signal. For a reflecting cavity in particular, its capacity to store field energy does not establish that the same energy reaches infinity. A weak output channel can make that question well defined, but its dissipation and associated correlations must be included when relating internal field statistics to an escaping entropy flux.

Our purpose is to examine, within the unmodified Schwarzschild geometry, how the geodesic motion of an atomic ensemble, the finite duration of atom-field coupling, and the spatial structure of a selected mode enter the relation between emission, absorption, and radiation entropy. We use the timelike Raychaudhuri equation to characterize radial atomic preparations and the retarded null phase to formulate their transition amplitudes. We compare release from rest at infinity, release from rest at a finite radius, and arrival with inward speed at infinity. Keeping the geometry fixed allows the finite-gap response to be separated from the effects of interaction endpoints and reflecting walls. We also formulate the horizon-area comparison in terms of absorbed Killing energy and distinguish the entropy generated inside a cavity from the entropy eventually transported through an output port.

The presentation first develops the timelike focusing relations and the atom-field response on radial geodesics, then considers how release conditions enter the near-horizon and finite-interaction descriptions. A separate treatment of the horizon's null generators establishes the energy requirements for an area-entropy comparison. The finite-cavity analysis subsequently develops special-function amplitudes for outgoing and standing modes with different switching profiles and examines the large-gap limit at fixed exterior walls before the discussion of entropy and output energy. We use metric signature \((+,-,-,-)\) and units with \(c=1\), while retaining \(G\), \(\hbar\), and \(k_B\) explicitly. The quantity \(e\) denotes specific Killing energy, \(\kappa\) is Schwarzschild surface gravity, \(\nu\) is the Killing angular frequency of the selected field mode, and \(\Omega\) is the proper atomic transition angular frequency.

\section{Raychaudhuri dynamics and the atom-field transition}
\label{sec2}
We consider the exterior of a Schwarzschild black hole of mass \(M\). In Schwarzschild coordinates, the line element is
\begin{equation} ds^2=f(r)\,dt^2-\frac{dr^2}{f(r)}-r^2(d\theta^2+\sin^2\theta\,d\phi^2), \label{2.1} \end{equation}
where
\begin{equation}\begin{aligned} f(r)&=1-\frac{r_s}{r},\\ r_s&=2GM,\\ \kappa&=\frac{1}{2r_s} \end{aligned}\label{2.2}\end{equation}
and \(\kappa\) is the surface gravity with the Schwarzschild time normalized at infinity. We work on the exterior radial interval \(r>r_s\) and treat the atomic motion as that of test particles, so the background remains fixed during the transition calculation.

A stationary congruence of inward radial timelike geodesics is specified by a common positive specific Killing energy \(e\). The first integrals of the geodesic equations and the associated unit four-velocity are
\begin{equation}\begin{aligned} e&=f(r)\frac{dt}{d\tau},\\ w_e(r)&=\sqrt{e^2-f(r)},\\ \frac{dr}{d\tau}&=-w_e(r), \end{aligned}\label{2.3}\end{equation}
where
\begin{equation}\begin{aligned} U^a&=\left(\frac{e}{f},-w_e,0,0\right),\\ U^aU_a&=1, \end{aligned}\label{2.4}\end{equation}
with \(\tau\) the proper time along each orbit. The ingoing branch is defined wherever \(w_e>0\). A congruence launched from a finite turning radius is therefore considered only below that radius. The velocity one-form is locally the gradient of a scalar, since \(U_a dx^a=e\,dt+(w_e/f)\,dr\). Consequently the vorticity vanishes. The four-acceleration also vanishes because the worldlines are geodesic.

The scalar expansion measures the logarithmic proper-time variation of an infinitesimal comoving three-volume. For the chosen stationary congruence, the Schwarzschild volume element gives
\begin{equation} \Theta_e=\nabla_aU^a=\frac{1}{r^2}\frac{d}{dr}(r^2U^r)=\frac{f'(r)}{2w_e}-\frac{2w_e}{r}, \label{2.5} \end{equation}
where the prime denotes differentiation with respect to \(r\). The eigenvalues of the projected velocity gradient along the radial direction and either transverse direction are
\begin{equation}\begin{aligned} \lambda_r&=\frac{f'}{2w_e},\\ \lambda_\perp&=-\frac{w_e}{r},\\ \Theta_e&=\lambda_r+2\lambda_\perp. \end{aligned}\label{2.6}\end{equation}
Their unequal values describe radial stretching together with transverse contraction. The trace-free part gives the shear invariant
\begin{equation} \sigma_{ab}\sigma^{ab}=\frac{2}{3}(\lambda_r-\lambda_\perp)^2=\frac{2}{3}\left(\frac{f'}{2w_e}+\frac{w_e}{r}\right)^2. \label{2.7} \end{equation}
Outside the central singularity the Schwarzschild geometry is Ricci-flat. With vanishing vorticity and four-acceleration, the timelike Raychaudhuri equation \cite{Kar:2006ms} becomes
\begin{equation} \frac{d\Theta_e}{d\tau}=-\frac{\Theta_e^2}{3}-\sigma_{ab}\sigma^{ab}. \label{2.8} \end{equation}
Direct differentiation of Eq. \eqref{2.5} along the trajectory, using \(d/d\tau=-w_e\,d/dr\), reproduces Eq. \eqref{2.8} with the shear in Eq. \eqref{2.7}. Thus, the focusing law describes a freely falling family of atoms, rather than an acceleration of any individual atom. The expansion and shear are finite at a horizon crossing with fixed \(e>0\), even though the Schwarzschild coordinate component \(U^t\) diverges there.

To relate the geodesic kinematics to the field sampled by an atom, we use the exterior tortoise coordinate \(r_*\) and retarded time \(u\), defined up to additive constants by
\begin{equation}\begin{aligned} r_*&=r+r_s\ln\left(\frac{r}{r_s}-1\right),\\ \frac{dr_*}{dr}&=\frac{1}{f(r)},\\ u&=t-r_*. \end{aligned}\label{2.9}\end{equation}
The outgoing eikonal phase has a particularly simple derivative along an ingoing geodesic,
\begin{equation} \frac{du}{d\tau}=\frac{dt}{d\tau}-\frac{dr_*}{dr}\frac{dr}{d\tau}=\frac{e+w_e}{f}=\frac{1}{e-w_e}, \label{2.10} \end{equation}
where we used \(f=e^2-w_e^2\). The positive quantity \(\nu\,du/d\tau\) is the instantaneous angular frequency of an outgoing mode as measured by the atom, when \(\nu>0\) denotes its Killing angular frequency at infinity. The geometric relation in Eq. \eqref{2.10} uses the same geodesic flow that enters Raychaudhuri's equation, but it also depends on the outgoing null phase. Focusing by itself does not select a quantum state or determine a transition probability.

We adopt the outgoing reduced scalar mode used in the near-horizon treatment of Scully \emph{et al.} \cite{Scully:2017utk}. The following mode and atom--field interaction are inherited from that quantum-optical framework, whereas the congruence-dependent relations derived above follow from the Schwarzschild geodesics. Its phase along the trajectory is
\begin{equation} F_\nu[z_e(\tau)]=e^{-i\nu u[z_e(\tau)]}. \label{2.11} \end{equation}
We absorb a constant mode amplitude into a real effective coupling \(g\). The outgoing-wave form describes a selected mode in a region where the radial scattering potential can be neglected. It is not a standing-wave boundary condition for a finite reflecting cavity. We take the selected field mode initially to be empty in the stationary exterior state and the atom initially in its lower level, separated from the upper level by proper angular frequency \(\Omega>0\). A real switching function \(\chi(\tau)\) specifies the interval and strength of their interaction. The interaction Hamiltonian for the selected mode is
\begin{equation}\begin{aligned} \hat H_I(\tau)&=\hbar g\chi(\tau)\left(\hat\sigma_+e^{i\Omega\tau}+\hat\sigma_-e^{-i\Omega\tau}\right)\\ & \times \left(\hat a_\nu F_\nu[z_e(\tau)]+\hat a_\nu^\dagger F_\nu^*[z_e(\tau)]\right). \end{aligned}\label{2.12}\end{equation}
Here \(\hat\sigma_+\) and \(\hat\sigma_-\) raise and lower the atomic state, while \(\hat a_\nu\) and \(\hat a_\nu^\dagger\) annihilate and create a field quantum. At first order in \(g\), the counterrotating term creates a photon while exciting a ground-state atom. The corresponding transition amplitude and the amplitude for excitation by absorption of an initially present photon are, respectively,
\begin{equation} \mathcal A_{\mathrm{em}}=-ig\int_{\tau_i}^{\tau_f}d\tau\,\chi(\tau)e^{i\Omega\tau}F_\nu^*[z_e(\tau)], \label{2.13} \end{equation}
and
\begin{equation} \mathcal A_{\mathrm{abs}}=-ig\int_{\tau_i}^{\tau_f}d\tau\,\chi(\tau)e^{i\Omega\tau}F_\nu[z_e(\tau)]. \label{2.14} \end{equation}
The corresponding single-atom probabilities are \(P_{\mathrm{em}}=|\mathcal A_{\mathrm{em}}|^2\) and \(P_{\mathrm{abs}}=|\mathcal A_{\mathrm{abs}}|^2\). The same trajectory, field normalization, and switching prescription must be used in both processes before their ratio is interpreted as a balance of emission and absorption rates for a dilute beam.

Release from rest at infinity gives \(e=1\) and \(w=\sqrt{r_s/r}\). The expansion and shear then simplify to
\begin{equation}\begin{aligned} \Theta&=-\frac{3w}{2r},\\ \sigma_{ab}\sigma^{ab}&=\frac{2}{3}\Theta^2,\\ \frac{d\Theta}{d\tau}&=-\Theta^2. \end{aligned}\label{2.15}\end{equation}
Let \(\tau_H\) be the proper time of horizon crossing, and set \(x=\tau_H-\tau\) for the remaining proper time outside the horizon. Integrating the final equality in Eq. \eqref{2.15} and evaluating the expansion at \(r=r_s\) gives
\begin{equation}\begin{aligned} \Theta_H&=-3\kappa,\\ \Theta(x)&=\frac{-3\kappa}{1+3\kappa x},\\ w(x)&=(1+3\kappa x)^{-1/3}. \end{aligned}\label{2.16}\end{equation}
The last identity also follows from integrating \(dr/d\tau=-\sqrt{r_s/r}\). Since \(\Theta/\Theta_H=(r_s/r)^{3/2}=w^3\), the outgoing frequency shift can now be written directly in terms of the congruence expansion,
\begin{equation} \frac{du}{d\tau}=\frac{1}{1-w}=\frac{1}{1-(\Theta/\Theta_H)^{1/3}}=\frac{1}{1-(1+3\kappa x)^{-1/3}}. \label{2.17} \end{equation}
The real cube root applies because the ratio of the two expansions is positive throughout the exterior trajectory. Although \(\Theta_H\) remains finite, the outgoing phase derivative diverges as \(x\) tends to zero. Integrating \(du/dx=-du/d\tau\) yields, for \(0<\kappa x\ll1\),
\begin{equation} u(x)=u_0-\frac{1}{\kappa}\ln\left(\frac{x}{x_0}\right)-2x+\frac{\kappa x^2}{3}+\mathcal{O}(\kappa^2x^3), \label{2.18} \end{equation}
where \(x_0>0\) is an arbitrary reference proper-time scale and \(u_0\) incorporates the additive phase convention. The remainder follows by expanding the exact expression in Eq. \eqref{2.17} in powers of \(\kappa x\). The logarithmic coefficient is fixed by the Schwarzschild surface gravity, whereas the regular linear term specifies the leading frequency correction in the atomic transition integral.

For comparison with the extended outgoing-mode calculation, we take the idealized interaction to reach the horizon, replace the slowly varying mode amplitude by its horizon value, and extend the leading near-horizon integral to \(x\in(0,\infty)\) with an adiabatic convergence factor. The relevant asymptotic regime is \(\Omega/\kappa\gg1\), with \(\nu/\kappa\) held fixed, so the oscillatory integral probes proper times of order \(\Omega^{-1}\) near the horizon. An abrupt upper cavity edge need not obey this approximation and will be treated through its finite integration limits rather than through the extension used here. Discarding the quadratic and higher terms in Eq. \eqref{2.18}, the emission amplitude is equal, up to a phase of unit modulus, to \(-ig\) times
\begin{equation} I_{\mathrm{em}}=\lim_{\epsilon\downarrow0}\int_0^\infty dx\,\left(\frac{x}{x_0}\right)^{-i\nu/\kappa}\exp\left[-\bigl(\epsilon+i(\Omega+2\nu)\bigr)x\right]. \label{2.19} \end{equation}
The omitted quadratic phase contributes at relative order \(\nu\kappa/\Omega^2\) under this frequency ordering within the constant-amplitude near-horizon model. Writing \(a=\nu/\kappa>0\) and \(B_+=\Omega+2\nu>0\), the integral in Eq. \eqref{2.19} is an analytic continuation of the Euler gamma integral,
\begin{equation} I_{\mathrm{em}}=\lim_{\epsilon\downarrow0}x_0^{ia}\,\Gamma(1-ia)(\epsilon+iB_+)^{-1+ia}, \label{2.20} \end{equation}
where the complex power uses the principal logarithm and \(\arg(\epsilon+iB_+)\) tends to \(\pi/2\) from below. The gamma-function identity
\begin{equation} |\Gamma(1-ia)|^2=\frac{\pi a}{\sinh(\pi a)} \label{2.21} \end{equation}
then produces the single-atom excitation and photon-emission probability
\begin{equation} P_{\mathrm{em}}=\frac{g^2}{(\Omega+2\nu)^2}\,\frac{2\pi\nu/\kappa}{\exp(2\pi\nu/\kappa)-1}. \label{2.22} \end{equation}
This expression is the leading extended-mode result. For \(r_s=1\), so that \(\kappa=1/2\) in the units of Ref. \cite{Scully:2017utk}, it agrees with Eq. (B13) of Scully \emph{et al.}, including its frequency-dependent prefactor. The Planck denominator originates from the logarithmic phase and gamma-function modulus, while the factor \((\Omega+2\nu)^{-2}\) retains the regular linear contribution \(-2x\) in Eq. \eqref{2.18}.

Absorption follows from replacing \(F_\nu^*\) by \(F_\nu\) in Eq. \eqref{2.13} while leaving the atomic excitation phase unchanged. In the same extended near-horizon model, with \(\Omega>2\nu\) so that the relevant complex-power branch is unchanged, we find
\begin{equation} P_{\mathrm{abs}}=\frac{g^2}{(\Omega-2\nu)^2}\,\frac{2\pi\nu/\kappa}{1-\exp(-2\pi\nu/\kappa)} .\label{2.23} \end{equation}
Therefore, the ratio of the two probabilities is
\begin{equation} \frac{P_{\mathrm{em}}}{P_{\mathrm{abs}}}=\exp\left(-\frac{2\pi\nu}{\kappa}\right)\left(\frac{\Omega-2\nu}{\Omega+2\nu}\right)^2. \label{2.24} \end{equation}
For an atomic gap much larger than the field frequency, \(\Omega\gg\nu\), the prefactor ratio tends to unity, and the familiar Boltzmann factor is recovered with relative corrections of order \(\nu/\Omega\). This limit refers to the outgoing mode and the extended interaction, not to an arbitrary finite cavity. The exact congruence identities remain applicable when the release energy changes, whereas transition probabilities additionally depend on the mode profile, switching function, and integration endpoints.

\section{Radial infall and HBAR entropy}
\label{sec3}
The geodesic energy \(e\) distinguishes atomic preparations that encounter the same Schwarzschild horizon with different local kinematics. We compare atoms released from rest at infinity, atoms released from rest at a finite radius \(r_0\), and atoms arriving from infinity with an inward speed \(v_\infty\) relative to the asymptotic static frame. The corresponding conserved energies are
\begin{equation}\begin{aligned} e_{\infty,0}&=1,\\ e_{r_0}&=\sqrt{1-\frac{r_s}{r_0}},\\ e_{\infty,v}&=\frac{1}{\sqrt{1-v_\infty^2}} \end{aligned}\label{3.1}\end{equation}
The finite-release family has \(r_0>r_s\) and \(0<e_{r_0}<1\), whereas an atom entering with nonzero speed at infinity has \(0<v_\infty<1\) and \(e_{\infty,v}>1\). Throughout the comparison we retain the positive-energy ingoing branch defined in Eq. \eqref{2.3}. We compare the same outgoing scalar mode and the same proper atomic gap \(\Omega\), with the interaction interval stated separately for each preparation.

The horizon limit of the expansion in Eq. \eqref{2.5} and of the shear invariant in Eq. \eqref{2.7} is
\begin{equation}\begin{aligned} \Theta_H(e)&=\kappa\left(\frac{1}{e}-4e\right),\\ \left.\sigma_{ab}\sigma^{ab}\right|_H&=\frac{2\kappa^2}{3}\left(\frac{1}{e}+2e\right)^2. \end{aligned}\label{3.2}\end{equation}
Consequently, the atomic congruence contracts at horizon crossing for \(e>1/2\), expands there for \(0<e<1/2\), and has zero instantaneous volume expansion for \(e=1/2\). The shear does not vanish in the last case. In particular, the Raychaudhuri equation gives
\begin{equation}\begin{aligned} \Theta_H\left(\frac{1}{2}\right)&=0,\\ \left.\frac{d\Theta_{1/2}}{d\tau}\right|_H&=-6\kappa^2. \end{aligned}\label{3.3}\end{equation}
The vanishing expansion therefore represents a cancellation between radial stretching and transverse contraction, not an absence of tidal deformation. Unlike the \(e=1\) congruence, a generic fixed-energy congruence does not obey \(d\Theta_e/d\tau=-\Theta_e^2\), since its shear is not \(2\Theta_e^2/3\).

\begin{figure}
\centering
\includegraphics[width=\columnwidth]{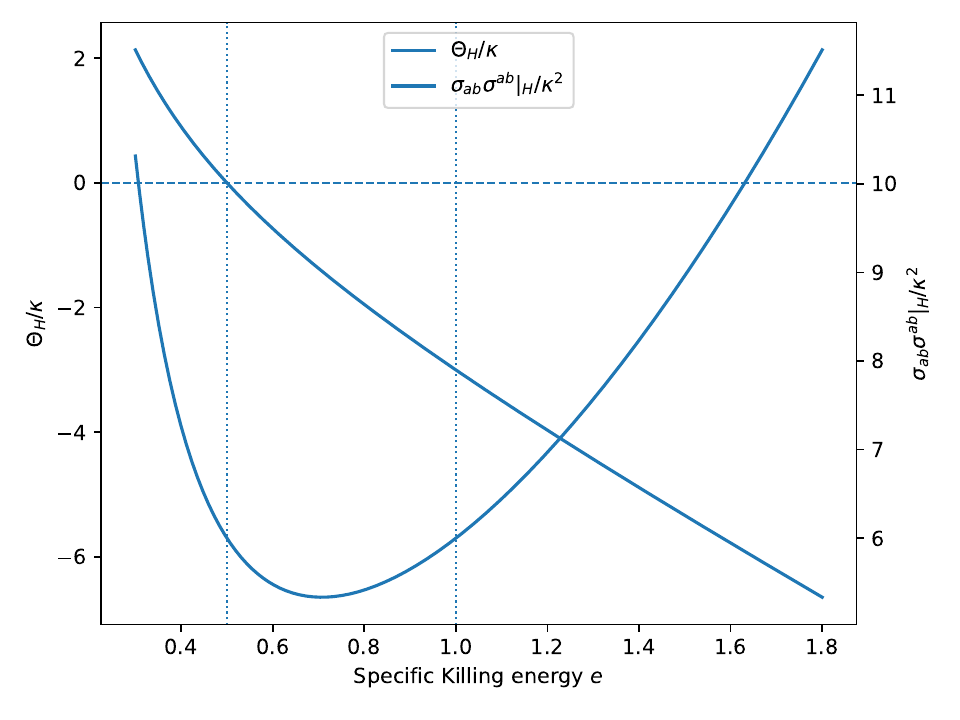}
\caption{Horizon expansion and shear versus infall preparation. Normalized horizon expansion (left axis) and shear invariant (right axis) as functions of the specific Killing energy \(e\).}
\label{fig:horizon-kinematics}
\end{figure}

Figure \ref{fig:horizon-kinematics} shows that the horizon expansion decreases monotonically with \(e\) and changes sign at \(e=1/2\). The shear invariant remains positive throughout the plotted interval and attains its minimum \(16\kappa^2/3\) at \(e=1/\sqrt{2}\), as follows from Eq. \eqref{3.2}. In particular, the preparation with zero expansion has \(\sigma_{ab}\sigma^{ab}|_H=6\kappa^2\). The two invariants therefore describe distinct aspects of the deformation of the infalling congruence.

To determine which aspects of the atom-field response depend on these differences, we use the remaining proper time \(x=\tau_H-\tau\) defined in Section \ref{sec2}. For an orbit with fixed \(e>0\), the relation between radius and remaining time is exactly
\begin{equation} x_e(r)=\int_{r_s}^{r}\frac{dR}{\sqrt{e^2-f(R)}}. \label{3.4} \end{equation}
The integral is evaluated only on the ingoing branch and, for finite release, at radii below the turning point \(r_0\). Integrating \(dr/dx=w_e\) about the horizon gives
\begin{equation} r_e(x)=r_s+ex-\frac{\kappa x^2}{2}+\frac{2e\kappa^2x^3}{3}+\mathcal{O}_e(\kappa^3x^4). \label{3.5} \end{equation}
Here and below, the subscript on a remainder indicates that its coefficient may depend on fixed \(e\). The expansion applies for positive \(x\) sufficiently close to the horizon, with both \(\kappa x\ll1\) and \(\kappa x/e\ll1\). The second restriction is needed when the release energy is small. Substitution into the exact frequency shift in Eq. \eqref{2.10} yields
\begin{equation} \frac{du_e}{d\tau}=\frac{1}{\kappa x}+2e-\frac{2\kappa x}{3}+\mathcal{O}_e(\kappa^2x^2). \label{3.6} \end{equation}
Integration with respect to \(x\), using \(d\tau=-dx\), then gives
\begin{equation} u_e(x)=u_{0,e}-\frac{1}{\kappa}\ln\left(\frac{x}{x_0}\right)-2ex+\frac{\kappa x^2}{3}+\mathcal{O}_e(\kappa^2x^3). \label{3.7} \end{equation}
The arbitrary positive scale \(x_0\) and constant \(u_{0,e}\) fix only an overall phase of a single-atom amplitude. Equations \eqref{3.5}-\eqref{3.7} follow by Taylor expansion of the exact geodesic and retarded-time equations, so their stated remainders concern fixed positive \(e\) and do not describe a limit uniform as \(e\) approaches zero. The coefficient of the logarithm, which supplies the horizon-related spectral factor, is independent of the atomic preparation. In contrast, the first regular term is proportional to \(e\), while the quadratic term is independent of \(e\) at the displayed order. In particular, the \(e=1\) limit reproduces Eq. \eqref{2.18}.

An atom released from rest at \(r_0\) has its radial turning point at the release event. Its proper time from release to the horizon follows from Eq. \eqref{3.4}. Substituting \(r_0=r_s/(1-e^2)\) gives the exact result
\begin{equation} x_{\mathrm{rel}}(e)=\frac{r_s}{(1-e^2)^{3/2}}\left[\arcsin(e)+e\sqrt{1-e^2}\right], \label{3.8} \end{equation}
and such a relation applies for \(0<e<1\), with \(\arcsin(e)\) on its principal real branch. The stationary velocity field with fixed \(e<1\) has a divergent radial velocity gradient at its turning point, even though the individual released geodesic is regular. We therefore use the stationary congruence only below \(r_0\) and distinguish its expansion from the initial configuration of a finite packet of atoms. For a finite-release experiment we place the upper interaction boundary at \(r_t<r_0\), allow the coupling to rise smoothly after the atom crosses that radius, and set it to zero outside the specified interaction interval. An interaction beginning exactly at release can also be represented by the single-worldline amplitude, but it must not be assigned the stationary congruence expansion at the turning point.

Let \(r_b\) and \(r_t\) denote the lower and upper radii of an interaction region, with \(r_s<r_b<r_t\). We define \(x_b=x_e(r_b)\) and \(x_t=x_e(r_t)\), so \(0<x_b<x_t\). For finite release, \(x_t<x_{\mathrm{rel}}\) when the upper boundary is strictly below \(r_0\). Writing \(\chi_e(x)=\chi(\tau_H-x)\), we retain the exact retarded-time dependence through
\begin{equation} u_e(x)=u_e(x_\star)-\int_{x_\star}^{x}\frac{dy}{e-\sqrt{e^2-f[r_e(y)]}}, \label{3.9} \end{equation}
where \(x_\star\) is any positive reference time on the same orbit. The expression is exact over the allowed radial interval and fixes the phase without expanding about the horizon. In terms of the emission and absorption amplitudes in Eqs. \eqref{2.13} and \eqref{2.14}, the common factor \(-ig e^{i\Omega\tau_H}\) drops from their ratio. We may therefore define
\begin{equation} J_{\pm,\nu}[e,\chi]=\int_{x_b}^{x_t}dx\,\chi_e(x)\exp\left[-i\Omega x\pm i\nu u_e(x)\right], \label{3.10} \end{equation}
and
\begin{equation} q_\nu[e,\chi;r_b,r_t]=\frac{|J_{+,\nu}[e,\chi]|^2}{|J_{-,\nu}[e,\chi]|^2}, \label{3.11} \end{equation}
where plus sign denotes simultaneous atomic excitation and photon emission, and the minus sign denotes excitation by absorption. We assume a nonzero absorption probability when forming the ratio. The expression also applies to a switching profile that occupies only part of the indicated radial interval. It makes the dependence on release energy, initial coupling, and finite endpoints explicit without assigning a thermal character to an arbitrary finite interaction.

For comparison with the extended outgoing-wave result, we next examine the near-horizon form of these integrals. We hold \(e>0\) and the previously introduced ratio \(a=\nu/\kappa>0\) fixed and take the atomic gap large compared with \(\kappa\) and \(2e\nu\). In the idealized calculation the coupling is constant, the field amplitude is replaced by its near-horizon value, and the upper limit is extended to infinite remaining proper time with an adiabatic regulator. Within the linear-phase approximation to Eq. \eqref{3.7}, define the following:
\begin{equation}\begin{aligned} B_+&=\Omega+2e\nu,\\ B_-&=\Omega-2e\nu. \end{aligned}\label{3.12}\end{equation}
The condition \(\Omega>2e\nu\) keeps both \(B_+\) and \(B_-\) positive and fixes the analytic-continuation branches used below. Retaining only the logarithmic and linear terms in Eq. \eqref{3.7}, the extended integrals are
\begin{equation} J_{\pm,\nu}^{\mathrm{ext}}(e)=\lim_{\epsilon\downarrow0}x_0^{\pm ia}\Gamma(1\mp ia)(\epsilon+iB_\pm)^{-1\pm ia}. \label{3.13} \end{equation}
We have suppressed the constant phase of modulus one. As in Section \ref{sec2}, the complex power uses the principal logarithm and the positive regulator is removed only after evaluating the convergent Laplace integral. The quadratic term in the exact near-horizon phase changes the amplitudes by a relative amount of order \(\nu\kappa/\Omega^2\) for fixed \(e\) and \(\nu/\kappa\), provided the near-horizon contribution is isolated from finite-endpoint terms. This estimate does not cover an interaction cut off abruptly far from the horizon.

Taking the squared moduli and using Eq. \eqref{2.21} gives the emission and absorption probabilities in this extended approximation,
\begin{equation} P_{\mathrm{em}}^{\mathrm{ext}}(e)=\frac{g^2}{(\Omega+2e\nu)^2}\frac{2\pi\nu/\kappa}{\exp(2\pi\nu/\kappa)-1} \label{3.14} \end{equation}
and
\begin{equation} P_{\mathrm{abs}}^{\mathrm{ext}}(e)=\frac{g^2}{(\Omega-2e\nu)^2}\frac{2\pi\nu/\kappa}{1-\exp(-2\pi\nu/\kappa)} \label{3.15} \end{equation}
Their ratio is
\begin{equation} q_\nu^{\mathrm{ext}}(e)=\exp\left(-\frac{2\pi\nu}{\kappa}\right)\left(\frac{\Omega-2e\nu}{\Omega+2e\nu}\right)^2. \label{3.16} \end{equation}
The logarithmic phase supplies the same exponential for every fixed positive \(e\), while the regular linear phase changes the rational factor. The resulting relations for the three preparations are obtained without changing the Schwarzschild surface gravity. Release from rest at infinity yields
\begin{equation} q_{\nu,\infty 0}^{\mathrm{ext}}=\exp\left(-\frac{2\pi\nu}{\kappa}\right)\left(\frac{\Omega-2\nu}{\Omega+2\nu}\right)^2, \label{3.17} \end{equation}
release from rest at a finite radius gives
\begin{equation} q_{\nu,r_0}^{\mathrm{ext}}=\exp\left(-\frac{2\pi\nu}{\kappa}\right)\left(\frac{\Omega-2\nu\sqrt{1-r_s/r_0}}{\Omega+2\nu\sqrt{1-r_s/r_0}}\right)^2, \label{3.18} \end{equation}
and for an inward motion at infinity with speed \(v_\infty\), the corresponding expression is
\begin{equation} q_{\nu,v_\infty}^{\mathrm{ext}}=\exp\left(-\frac{2\pi\nu}{\kappa}\right)\left(\frac{\Omega-2\nu/\sqrt{1-v_\infty^2}}{\Omega+2\nu/\sqrt{1-v_\infty^2}}\right)^2. \label{3.19} \end{equation}
These are ratios for the same idealized extended interaction, not predictions that an atom released at finite \(r_0\) actually interacts throughout the extended interval. In a physical finite-release arrangement the value of \(q_\nu\) must instead be computed from Eqs. \eqref{3.9}-\eqref{3.11} with its actual boundaries and switching. In particular, the formula in Eq. \eqref{3.18} cannot be extrapolated toward \(\Omega=2e\nu\), where the asymptotic hierarchy and the extended absorption integral cease to be reliable.

The finite-release choice \(r_0=4r_s/3\) provides a revealing example. It gives \(e=1/2\), and the formal extended ratio becomes
\begin{equation} q_{\nu,4r_s/3}^{\mathrm{ext}}=\exp\left(-\frac{2\pi\nu}{\kappa}\right)\left(\frac{\Omega-\nu}{\Omega+\nu}\right)^2. \label{3.20} \end{equation}
Although the horizon expansion vanishes in this preparation by Eq. \eqref{3.3}, the spectral exponential remains finite and its scale is unchanged. For the stated large-gap ordering, Eq. \eqref{3.16} further gives
\begin{equation} q_\nu^{\mathrm{ext}}(e)=\exp\left(-\frac{2\pi\nu}{\kappa}\right)\left[1-\frac{8e\nu}{\Omega}+\mathcal{O}_e\left(\frac{\nu^2}{\Omega^2}\right)\right]. \label{3.21} \end{equation}
The remainder displayed here comes from expanding the rational factor at fixed \(e\). The further quadratic-phase correction discussed above is a separate approximation error. The coefficient of the first inverse-gap term assumes the constant radial mode amplitude chosen in Section \ref{sec2}. Thus, the limiting exponential is common to the three preparations within the stated outgoing-wave model, but the finite-gap deviations need not be identical under changes of the atomic preparation or the radial field weight.

The finite upper endpoint can alter the ratio even in the presence of the same logarithmic phase. To exhibit this dependence analytically, suppose a rectangular switching interval lies entirely in the near-horizon region where Eq. \eqref{3.7} may be truncated after its linear term. With a constant amplitude for the outgoing mode, the corresponding approximate integrals are
\begin{equation} J_{\pm,\nu}^{\mathrm{lin}}(x_b,x_t)=x_0^{\pm ia}\int_{x_b}^{x_t}dx\,x^{\mp ia}\exp(-iB_\pm x). \label{3.22} \end{equation}
Define the lower incomplete gamma function by analytic continuation from its standard integral in the right half-plane. The endpoint primitive, with the same convergence prescription as before, is
\begin{equation} \mathcal G_\pm(X)=\lim_{\epsilon\downarrow0}x_0^{\pm ia}(\epsilon+iB_\pm)^{-1\pm ia}\gamma\left(1\mp ia,(\epsilon+iB_\pm)X\right). \label{3.23} \end{equation}
It follows that the finite-window ratio in the linear-phase approximation is
\begin{equation} q_\nu^{\mathrm{lin}}(e;x_b,x_t)=\frac{|\mathcal G_+(x_t)-\mathcal G_+(x_b)|^2}{|\mathcal G_-(x_t)-\mathcal G_-(x_b)|^2}. \label{3.24} \end{equation}
These expressions retain the two boundary contributions and their relative phases. The approximation requires the entire interval, including its upper endpoint, to satisfy the near-horizon restrictions stated after Eq. \eqref{3.5}. For an atom released at \(4r_s/3\), the actual release-to-horizon duration in Eq. \eqref{3.8} is not confined to that small interval. The finite-release rate cannot therefore be obtained by inserting the complete release interval into Eq. \eqref{3.24}. Equations \eqref{3.9}-\eqref{3.11} provide the exact outgoing-phase prescription in that case.

An interaction terminating at \(r_b>r_s\) excludes the logarithmic endpoint itself. For fixed positive \(x_b\), the phase is smooth on the finite interval, and a sharp entrance or exit produces oscillatory boundary terms at the same inverse-gap order as the integrals in Eq. \eqref{3.13}. Those contributions are not generally weighted by the extended thermal exponential. If the switching and its endpoint values are sufficiently smooth, integration by parts suppresses the boundary terms, but the resulting finite response still depends on the chosen profile and wall positions. We do not infer an exact Boltzmann ratio from the near-horizon series alone.

To translate a transition-rate ratio into radiation entropy, consider a dilute sequence of identically prepared ground-state atoms injected at uncorrelated Schwarzschild times, with mean arrival rate \(\mathcal R\). We assume that the perturbative transition probability per atom is small, that successive atoms do not retain phase coherence in the selected mode, and that mode leakage and competing dissipative processes are negligible on the relaxation timescale. In this regime the coarse-grained photon-number probabilities \(p_m(t)\), where \(m\) is the photon occupation number, follow the birth-death master equation of the atom-field model \cite{Scully:2017utk},
\begin{equation}\begin{aligned} \frac{dp_m}{dt}&=\mathcal R P_{\mathrm{em}}\left[mp_{m-1}-(m+1)p_m\right]
\\ &+\mathcal R P_{\mathrm{abs}}\left[(m+1)p_{m+1}-mp_m\right]. \end{aligned}\label{3.25}\end{equation}
The convention \(p_{-1}=0\) applies at the vacuum boundary. Emission into a state containing \(m\) photons carries the stimulated factor \(m+1\), whereas absorption carries \(m\). For a fixed nonzero absorption rate and a ratio \(0\leq q_\nu=P_{\mathrm{em}}/P_{\mathrm{abs}}<1\), detailed balance between adjacent photon numbers gives the normalizable stationary solution
\begin{equation} p_m^{\mathrm{ss}}=(1-q_\nu)q_\nu^m. \label{3.26} \end{equation}
The endpoint \(q_\nu=0\) gives the stationary vacuum, while a finite logarithmic entropy slope requires \(0<q_\nu<1\).
The solution has mean occupation and von Neumann entropy
\begin{equation}\begin{aligned} \bar n_\nu^{\mathrm{ss}}&=\frac{q_\nu}{1-q_\nu},\\ S_\nu^{\mathrm{ss}}&=k_B\left[(\bar n_\nu^{\mathrm{ss}}+1)\ln(\bar n_\nu^{\mathrm{ss}}+1)-\bar n_\nu^{\mathrm{ss}}\ln\bar n_\nu^{\mathrm{ss}}\right]. \end{aligned}\label{3.27}\end{equation}
The entropy is that of the field mode after tracing out the atoms. It does not by itself determine whether the produced energy eventually escapes through a cavity port.

For an arbitrary normalized photon-number distribution with \(0<q_\nu<1\) fixed, the entropy derivative has the exact decomposition
\begin{equation} \frac{dS_\nu}{dt}=-k_B\ln q_\nu\,\frac{d\bar n_\nu}{dt}-k_B\sum_{m=0}^{\infty}\frac{dp_m}{dt}\ln\left(\frac{p_m}{p_m^{\mathrm{ss}}}\right), \label{3.28} \end{equation}
where the identity assumes that the sums converge and the probabilities appearing in the logarithm are positive on the relevant support. It follows by writing \(\ln p_m^{\mathrm{ss}}=\ln(1-q_\nu)+m\ln q_\nu\) and using probability normalization. When the mode distribution is sufficiently close to its stationary form for the second term to be negligible relative to the first, an incremental change in mode energy \(E_\nu=\hbar\nu\bar n_\nu\) satisfies
\begin{equation} \frac{dS_\nu}{dE_\nu}\simeq-\frac{k_B\ln q_\nu}{\hbar\nu}. \label{3.29} \end{equation}
The displayed approximation describes the first-order entropy change near stationarity, not a ratio of two nonzero fluxes at exact stationarity, where both time derivatives vanish. If \(q_\nu\geq1\), the no-leakage master equation has no normalizable stationary distribution of the form in Eq. \eqref{3.26}, and the near-steady entropy formula does not apply without additional dynamics.

For the extended outgoing response of Eq. \eqref{3.16}, the near-steady entropy increment per unit mode energy is
\begin{equation} \frac{dS_\nu}{dE_\nu}\simeq\frac{2\pi k_B}{\hbar\kappa}+\frac{2k_B}{\hbar\nu}\ln\left(\frac{\Omega+2e\nu}{\Omega-2e\nu}\right). \label{3.30} \end{equation}
The Hawking temperature associated with the Schwarzschild surface gravity is \(T_H=\hbar\kappa/(2\pi k_B)\) in our units. Expanding the logarithm at fixed \(e\) in the large-gap regime gives
\begin{equation} \frac{dS_\nu}{dE_\nu}\simeq\frac{1}{T_H}+\frac{8e k_B}{\hbar\Omega}+\mathcal{O}_e\left(\frac{k_B\nu^2}{\hbar\Omega^3}\right). \label{3.31} \end{equation}
The remainder in Eq. \eqref{3.31} describes the next term in the rational-prefactor contribution. Corrections from the omitted quadratic phase and from physical finite boundaries must be assessed independently. We recover the coefficient \(1/T_H\) when the large atomic gap suppresses the regular-phase correction and the interaction realizes the extended outgoing reference without appreciable endpoint contributions. The condition \(\Omega\gg\nu\) alone does not remove boundary effects from a finite cavity.

The first inverse-gap term is sensitive to the radial factor in the field sampled by a local atom. We examine this sensitivity without changing the outgoing phase or introducing the Schwarzschild scattering potential. Let a real, normalized amplitude \(A_e(x)\) multiply the outgoing mode, with a characteristic proper-time scale \(\ell_A>0\) and a finite initial slope \(b\). A four-dimensional massless scalar in its spherically symmetric sector has a local radial factor \(1/r\) relative to its reduced radial function. Along the same geodesic, we obtain
\begin{equation}\begin{aligned} A_e(x)&=1+bx+\mathcal{O}(x^2/\ell_A^2),\\ \frac{r_s}{r_e(x)}&=1-2e\kappa x+\mathcal{O}_e(\kappa^2x^2). \end{aligned}\label{3.32}\end{equation}
The factor \(r_s/r_e\) is normalized to unity at the horizon and has \(b=-2e\kappa\). We hold \(e>0\) and \(a=\nu/\kappa>0\) fixed, with the atomic gap large compared with \(\kappa\), \(2e\nu\), \(|b|\), and \(\ell_A^{-1}\). The gamma-function recurrence \(\Gamma(2\mp ia)=(1\mp ia)\Gamma(1\mp ia)\) then gives the weighted amplitude within the extended linear-phase calculation,
\begin{equation} \frac{J_{\pm,\nu}^{(b)}}{J_{\pm,\nu}^{(0)}}=1+\frac{b(1\mp ia)}{iB_\pm}+\mathcal{O}_{e,a}\left(\frac{1}{\Omega^2\ell_A^2}\right), \label{3.33} \end{equation}
where \(J_{\pm,\nu}^{(0)}\) denotes the constant-amplitude expression in Eq. \eqref{3.13}. The relative correction from the linear weight is exact when \(A_e(x)=1+bx\) within the linear-phase model. Taking the squared moduli and retaining the regular-phase contribution already present in Eq. \eqref{3.16} gives
\begin{equation} \ln q_\nu^{(b)}=-\frac{2\pi\nu}{\kappa}-\frac{8e\nu}{\Omega}-\frac{4b\nu}{\kappa\Omega}+\mathcal{O}_{e,a}\left(\frac{(\kappa+|b|+\ell_A^{-1})^2}{\Omega^2}\right). \label{3.34} \end{equation}
The error statement includes higher powers of the radial weight and terms beyond the linear outgoing phase, with fixed \(e\) and \(a\). For the local scalar weight \(r_s/r_e\), the two explicit inverse-gap corrections cancel. Consequently, the near-steady entropy coefficient has the asymptotic form
\begin{equation} \left.\frac{dS_\nu}{dE_\nu}\right|_{r_s/r}\simeq\frac{1}{T_H}+\mathcal{O}_{e,a}\left(\frac{k_B\kappa}{\hbar\Omega^2}\right). \label{3.35} \end{equation}
The cancellation is a statement about the leading radial weight of the potential-free outgoing scalar mode. It does not establish the behavior of a field with the full radial potential, a different detector coupling, or finite interaction boundaries. The common logarithmic phase remains independent of this choice, whereas the first subleading entropy coefficient does not.

\begin{figure}
\centering
\includegraphics[width=\columnwidth]{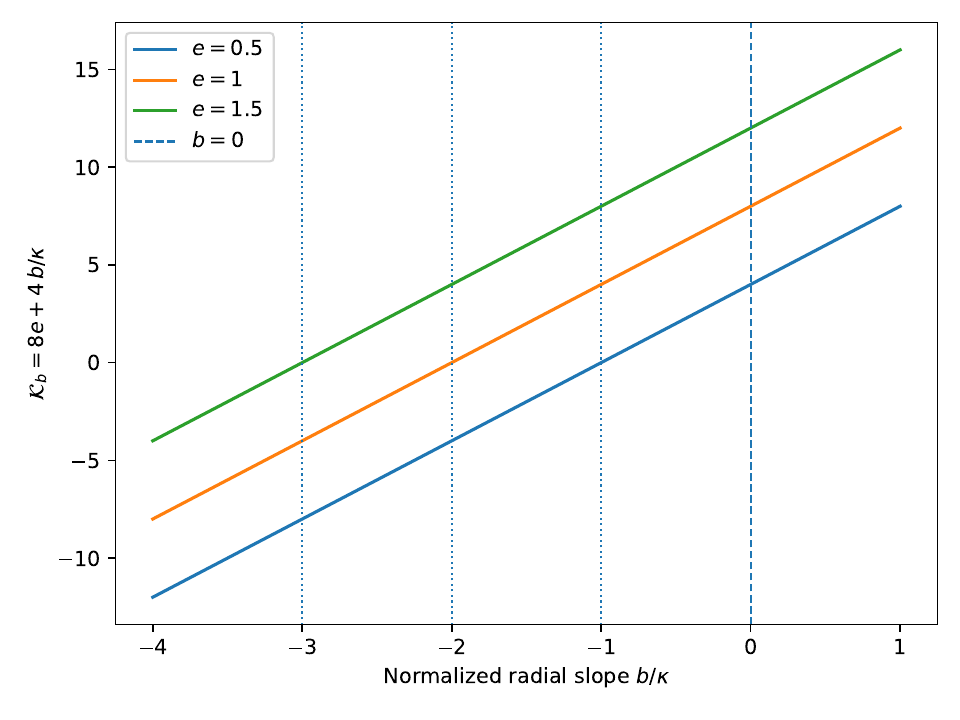}
\caption{First inverse-gap coefficient versus radial weighting. Leading inverse-gap entropy coefficient \(\mathcal K_b=8e+4b/\kappa\) versus normalized radial slope \(b/\kappa\) for three infall energies.}
\label{fig:radial-weight}
\end{figure}

Figure \ref{fig:radial-weight} displays the coefficient of \(k_B/(\hbar\Omega)\) in the departure of the near-steady entropy slope from \(1/T_H\), obtained by combining Eqs. \eqref{3.29} and \eqref{3.34}. The constant-amplitude choice \(b=0\) yields the positive coefficient \(8e\), whereas each curve crosses zero at the corresponding local scalar slope \(b/\kappa=-2e\). The sign of the leading correction reverses across that point. The zero indicates cancellation at first inverse-gap order within the extended outgoing-wave approximation, not exact equality with the thermal entropy slope at finite \(\Omega\).

For the special \(e=1\) congruence, Eq. \eqref{2.16} permits the entropy coefficient to be expressed using its horizon expansion,
\begin{equation} \frac{1}{T_H}=\frac{2\pi k_B}{\hbar\kappa}=\frac{6\pi k_B}{\hbar|\Theta_H(1)|}. \label{3.36} \end{equation}
No universal replacement of \(\kappa\) by \(|\Theta_H(e)|\) exists across the different preparations. The finite-release example with \(e=1/2\) has \(\Theta_H=0\) but retains the finite coefficient \(1/T_H\) in the extended large-gap limit. The stationary horizon scale is therefore encoded in the outgoing null phase, while the timelike expansion specifies an additional, release-dependent property of the atomic family. The entropy coefficient relates photon statistics to the energy assigned to the field mode. Its interpretation in terms of an actual change in horizon area requires a separate account of where that energy is deposited.

\section{Horizon area and the HBAR entropy balance}
\label{sec4}
The field entropy derived in Section \ref{sec3} concerns photons generated by infalling atoms, whereas a change in the black-hole area requires energy to cross the event horizon. These are distinct physical quantities. The timelike expansion \(\Theta_e\) characterizes neighboring atomic trajectories and may be positive, negative, or zero at horizon crossing. The expansion relevant to the area is instead that of the null generators of the horizon. An exactly stationary Schwarzschild horizon has no such expansion, even when the infalling atomic congruence is contracting. We therefore introduce a weak perturbation of Schwarzschild spacetime and compare the areas of horizons that settle to stationary states after different energy transfers.

The advanced coordinate \(v\) is regular at the future horizon \(\mathcal H^+\). Its null generators follow the Schwarzschild Killing field \(\xi^a\), whose normalization is inherited from the time coordinate at infinity. Along the background horizon,
\begin{equation}\begin{aligned} v&=t+r_*,\\ \xi^a&=\left(\frac{\partial}{\partial v}\right)^a\bigg|_{\mathcal H^+},\\ \xi^b\nabla_b\xi^a&=\kappa\xi^a. \end{aligned}\label{4.1}\end{equation}
Let \(\gamma\) denote the determinant of the induced metric on a spatial cross section of \(\mathcal H^+\), and let \(\vartheta\) and \(\varsigma_{ab}\) denote the expansion and shear of its generators. The twist vanishes because the generators are normal to a null hypersurface. For the unperturbed stationary horizon,
\begin{equation}\begin{aligned} \vartheta&=\frac{1}{\sqrt{\gamma}}\frac{d\sqrt{\gamma}}{dv},\\ \vartheta^{(0)}&=\varsigma_{ab}^{(0)}=0. \end{aligned}\label{4.2}\end{equation}
The superscript \((0)\) denotes a background quantity. The horizon expansion \(\vartheta\) must not be identified with the atomic expansion \(\Theta_e\) in Eq. \eqref{2.5}, since the former describes a null congruence and the latter a timelike one.

With the nonaffine parameter \(v\), the null counterpart of the Raychaudhuri law in Section \ref{sec2} takes the form
\begin{equation} \frac{d\vartheta}{dv}=\kappa\vartheta-\frac{\vartheta^2}{2}-\varsigma_{ab}\varsigma^{ab}-R_{ab}\xi^a\xi^b. \label{4.3} \end{equation}
Einstein's equation relates the Ricci focusing term to the stress tensor of energy entering the horizon,
\begin{equation} R_{ab}\xi^a\xi^b=8\pi G\,T_{ab}\xi^a\xi^b, \label{4.4} \end{equation}
where the trace term drops out because \(\xi^a\) is null. We assume a regular, weak stress-energy pulse, a horizon without newly formed caustics, and an eventual return to a stationary Schwarzschild state. The perturbation is small enough that the background value of \(\kappa\) can be used throughout the first-order calculation. Both \(\vartheta^2\) and \(\varsigma_{ab}\varsigma^{ab}\) contribute only beyond first order around the stationary background. The resulting equation is
\begin{equation} \frac{d\vartheta^{(1)}}{dv}-\kappa\vartheta^{(1)}=-8\pi G\,T_{ab}^{(1)}\xi^a\xi^b. \label{4.5} \end{equation}
Here \((1)\) indicates the term linear in the perturbation. On an event horizon the future stationary condition fixes the relevant solution. Imposing \(\vartheta^{(1)}\) to vanish in the distant future gives
\begin{equation} \vartheta^{(1)}(v,y)=8\pi G\int_v^{\infty}dv'\,e^{-\kappa(v'-v)}T_{ab}^{(1)}(v',y)\xi^a\xi^b, \label{4.6} \end{equation}
where \(y\) labels a generator. The integral is assumed convergent. For a pulse with nonnegative null energy flux, the first-order expansion is nonnegative. It can become positive before the pulse arrives because the location of an event horizon depends on the future evolution of spacetime. Its vanishing in the distant past and future, rather than at an arbitrary finite instant before the pulse, supplies the stationary endpoint condition needed below.

The area change between the initial and final stationary cross sections follows from the definition of \(\vartheta\). Replacing the perturbed area element by the background element \(\sqrt{\gamma_0}\,d^2y\) is sufficient at first order,
\begin{equation} \delta A_H=\int_{-\infty}^{\infty}dv\int d^2y\,\sqrt{\gamma_0}\,\vartheta^{(1)}(v,y). \label{4.7} \end{equation}
The energy carried into the horizon is measured with the same Killing field that defines the photon frequency at infinity. Its first-order flux is
\begin{equation} \delta E_H=\int_{-\infty}^{\infty}dv\int d^2y\,\sqrt{\gamma_0}\,T_{ab}^{(1)}\xi^a\xi^b, \label{4.8} \end{equation}
Integration of Eq. \eqref{4.5} over the complete horizon eliminates the endpoint contribution from \(d\vartheta^{(1)}/dv\). Equations \eqref{4.7} and \eqref{4.8} then yield the established physical-process area relation \cite{Mishra:2017sqs}
\begin{equation} \kappa\,\delta A_H=8\pi G\,\delta E_H. \label{4.9} \end{equation}
The statement concerns the net energy actually absorbed, not the incident atomic energy alone and not the energy of photons remaining outside the black hole. It is valid to first order for the specified weak process between stationary states. For comparison, differentiation of the Schwarzschild area of a stationary black hole gives
\begin{equation}\begin{aligned} A_H(M)&=4\pi r_s^2=16\pi G^2M^2,\\ \frac{dA_H}{dM}&=32\pi G^2M=\frac{8\pi G}{\kappa}. \end{aligned}\label{4.10}\end{equation}
Thus, the stationary mass variation independently verifies the coefficient in Eq. \eqref{4.9}. The result applies without assigning the atomic congruence an expansion equal to that of the horizon. In particular, the finite-release case \(e=1/2\), for which \(\Theta_H(e)=0\), does not prevent a positive area response when the black hole absorbs positive Killing energy.

To identify the area associated with escaped radiation, consider two weak processes beginning with the same black-hole mass. We label a reference process by \((0)\) and a process with an outgoing radiation channel by \((\gamma)\). Let \(E_{\mathrm{in}}^{(j)}\) be the total injected Killing energy of atoms and incoming fields in process \(j\). Let \(W_{\mathrm{ext}}^{(j)}\) be the signed work delivered by agents operating the switching or cavity apparatus. We denote by \(E_{\gamma,\infty}^{(j)}\) the energy of selected photons that actually reach infinity, by \(E_{\mathrm{other},\infty}^{(j)}\) the energy leaving through all other channels, and by \(E_{\mathrm{store}}^{(j)}\) the net increase in energy retained outside the horizon at the end of the process. All these energies use the normalization of the Schwarzschild Killing field at infinity. Energy conservation requires
\begin{equation} \delta E_H^{(j)}=E_{\mathrm{in}}^{(j)}+W_{\mathrm{ext}}^{(j)}-E_{\gamma,\infty}^{(j)}-E_{\mathrm{other},\infty}^{(j)}-E_{\mathrm{store}}^{(j)}. \label{4.11} \end{equation}
The absorbed energy includes the internal energy of excited atoms that subsequently enter the horizon. Hence the photon energy cannot be subtracted from a fixed incoming atomic energy without also accounting for the energy supplied to the atomic transition and for any external work.

We use \(\Delta_\gamma X=X^{(\gamma)}-X^{(0)}\) for the difference of a quantity between the two processes. Subtraction of their conservation laws gives
\begin{equation}\begin{aligned} \delta E_H^{(0)}-\delta E_H^{(\gamma)}&=\Delta_\gamma E_{\gamma,\infty}+\Delta_\gamma E_{\mathrm{other},\infty}\\ &+\Delta_\gamma E_{\mathrm{store}}-\Delta_\gamma E_{\mathrm{in}}-\Delta_\gamma W_{\mathrm{ext}}. \end{aligned}\label{4.12}\end{equation}
Suppose we compare processes with equal injected energy, equal externally supplied work, equal final exterior energy storage, and equal energy carried away through channels other than the selected photons. These conditions isolate the effect of the escaping photon energy. Writing \(\Delta E_{\gamma,\infty}\) for its difference, we obtain
\begin{equation}\begin{aligned} \Delta E_{\gamma,\infty}&=E_{\gamma,\infty}^{(\gamma)}-E_{\gamma,\infty}^{(0)},\\ \delta E_H^{(0)}-\delta E_H^{(\gamma)}&=\Delta E_{\gamma,\infty}. \end{aligned}\label{4.13}\end{equation}
The baseline can be chosen to have no escaping photons, but that choice is not needed for the subtraction. Applying Eq. \eqref{4.9} separately to each process yields
\begin{equation} \Delta A_{\mathrm{diff}}\equiv\delta A_H^{(0)}-\delta A_H^{(\gamma)}=\frac{8\pi G}{\kappa}\,\Delta E_{\gamma,\infty}. \label{4.14} \end{equation}
Both sides refer to the difference of the two first-order area gains. Nonlinear corrections have relative order set by the absorbed energy divided by the initial mass, provided the perturbations remain weak. Positive escaped energy makes \(\Delta A_{\mathrm{diff}}\) positive under the stated comparison. It does not imply that the horizon in the radiating process shrinks. With positive net energy absorption, each actual horizon area can increase while the radiating process produces the smaller increase.

The Bekenstein-Hawking entropy of a stationary Schwarzschild horizon is given by the established area law \cite{Wald:1999vt}
\begin{equation} S_{\mathrm{BH}}=\frac{k_BA_H}{4G\hbar}. \label{4.15} \end{equation}
The associated difference between final black-hole entropies in the two processes is consequently
\begin{equation} \Delta S_{\mathrm{BH,diff}}\equiv S_{\mathrm{BH}}^{(0)}-S_{\mathrm{BH}}^{(\gamma)}=\frac{k_B\Delta A_{\mathrm{diff}}}{4G\hbar}=\frac{\Delta E_{\gamma,\infty}}{T_H}. \label{4.16} \end{equation}
Here, \(T_H\) is the temperature defined in Section \ref{sec3} and evaluated for the common initial mass. Equality in Eq. \eqref{4.16} holds at the same first perturbative order as Eq. \eqref{4.9}. The difference of black-hole entropies is not itself the radiation entropy. In particular, the radiation does not have to be thermal for its escaped energy to determine \(\Delta A_{\mathrm{diff}}\) under the specified comparison.

For selected outgoing modes with positive Killing frequencies \(\nu\), let \(\Delta N_{\nu,\infty}\) denote the additional number of photons that reach infinity in the radiating process relative to the reference. We assume the output spectrum contains a finite total Killing energy, so that
\begin{equation} \Delta E_{\gamma,\infty}=\sum_{\nu}\hbar\nu\,\Delta N_{\nu,\infty}. \label{4.17} \end{equation}
The entropy of the generated field must be related to these escaped photons separately. In the near-steady regime of Eq. \eqref{3.29}, the entropy increment associated with a small change of occupation in each selected mode obeys
\begin{equation} \Delta S_{\mathrm{HBAR}}\simeq-k_B\sum_{\nu}(\ln q_\nu)\,\Delta N_{\nu,\infty}. \label{4.18} \end{equation}
For this identification we assume that the occupation increments relevant to the near-steady entropy law are subsequently transferred to the output without appreciable energy storage, additional mode mixing, or entropy-changing correlations. The mode statistics must remain sufficiently close to the stationary family in Eq. \eqref{3.26}, with \(0<q_\nu<1\). At exact stationarity of a closed mode, neither its mean occupation nor its entropy changes, so Eq. \eqref{4.18} cannot be interpreted as a nonzero steady output entropy flux without an additional open-system treatment.

When the outgoing response has the thermal large-gap ratio derived in Section \ref{sec3}, the logarithm in Eq. \eqref{4.18} supplies the same coefficient as the geometric energy relation. Under the stated entropy-transfer and energy-balance assumptions,
\begin{equation} \Delta S_{\mathrm{HBAR}}\simeq\frac{\Delta E_{\gamma,\infty}}{T_H}=\frac{k_B\Delta A_{\mathrm{diff}}}{4G\hbar}. \label{4.19} \end{equation}
The rightmost area is the reduction in horizon area gain relative to the reference infall. This interpretation gives a precise meaning to the positive photon-associated area appearing in the HBAR entropy relation of Scully \emph{et al.} \cite{Scully:2017utk}, without identifying it with a separate physical increase of the horizon caused by the escaping photons.

At finite atomic gap the equality of the two entropy coefficients does not hold exactly, even in the extended outgoing-wave approximation. For a common release energy \(e\), the rate ratio in Eq. \eqref{3.16} and the near-steady entropy formula give
\begin{equation} \Delta S_{\mathrm{HBAR}}-\frac{\Delta E_{\gamma,\infty}}{T_H}\simeq 2k_B\sum_{\nu}\Delta N_{\nu,\infty}\ln\left(\frac{\Omega+2e\nu}{\Omega-2e\nu}\right). \label{4.20} \end{equation}
The expression assumes the constant radial amplitude of the reduced outgoing mode, \(\Omega>2e\nu\) for every contributing mode, a large atomic gap relative to the frequencies in the outgoing-wave expansion, and negligible endpoint contributions. Its right-hand side is positive for positive occupation increments and fixed \(e>0\) within that model. The radial-weight sensitivity in Section \ref{sec3} shows that this first inverse-gap correction need not survive a change in how the local atom samples the scalar field. Finite interaction intervals can also change the sign and magnitude of the difference because their rate ratios need not equal the extended expression in Eq. \eqref{3.16}.

A cavity with perfectly reflecting walls can accumulate field energy without delivering photons to infinity. In that case photon generation alone does not define \(\Delta E_{\gamma,\infty}\), and the corresponding term in the area comparison vanishes if no selected photons escape. For an output port, the escaped energy must instead be determined from the flux at infinity after any frequency conversion, reflection, or loss. Its effect on horizon area follows from Eq. \eqref{4.12}, including changes in stored energy and the work performed by the apparatus. The transition amplitudes of Sections \ref{sec2} and \ref{sec3} do not specify these additional energy transfers. Accordingly, the comparison in Eq. \eqref{4.19} is conditional on the stated global energy balance and on an appropriate transfer of the near-steady field entropy to the output. The finite-cavity mode structure and switching profile enter the rate ratio, but the energy balance and the entropy transfer to the output require separate physical assumptions.

\section{Analytical finite-cavity response and departures from detailed balance}
\label{sec5}
The extended outgoing-wave response in Sections \ref{sec2} and \ref{sec3} isolates the logarithmic phase sampled by a falling atom, but it does not impose the boundary conditions of a finite cavity. We now separate the effects of a finite interaction interval, a reflective field profile, and the atomic preparation. The exact Schwarzschild geodesics determine the time dependence in every transition amplitude. We retain the potential-free reduced radial scalar model and distinguish closed forms for approximated phases from asymptotic results on the exact trajectory. Both wall radii remain strictly outside the horizon.

\subsection{Reduced scalar modes and switching}

We place stationary radial walls at \(r_b\) and \(r_t\), with the lower wall outside the horizon. Their optical separation, measured in the Schwarzschild tortoise coordinate, is
\begin{equation}\begin{aligned} r_s&<r_b<r_t,\\ L_*&=r_*(r_t)-r_*(r_b)=r_t-r_b+r_s\ln\left(\frac{r_t-r_s}{r_b-r_s}\right). \end{aligned}\label{5.1}\end{equation}
The wall radii are fixed in Schwarzschild coordinates during an atomic transit. A physical device maintaining those positions is accelerated relative to free fall, and changes in its energy are included in the external-work term introduced in Section \ref{sec4}. For an atom released from rest at a finite radius, we require \(r_t<r_0\), so that it enters the cavity on the ingoing branch without encountering its turning point there.

For a massless scalar field, we separate the four-dimensional Klein--Gordon equation using \(\Phi=\sum_{\ell,\mu}r^{-1}\psi_{\ell\mu}(t,r)Y_{\ell\mu}(\theta,\phi)\). The azimuthal index \(\mu\) distinguishes angular harmonics, and the reduced radial amplitude \(\psi_\ell\) for a fixed angular sector satisfies the separated wave equation
\begin{equation} \left[\frac{\partial^2}{\partial t^2}-\frac{\partial^2}{\partial r_*^2}+V_\ell(r)\right]\psi_\ell=0, \label{5.2} \end{equation}
and
\begin{equation} V_\ell(r)=f(r)\left[\frac{\ell(\ell+1)}{r^2}+\frac{r_s}{r^3}\right]. \label{5.3} \end{equation}
We use the reduced \(\ell=0\) model in a region where the radial potential is small compared with the squared frequencies of interest. In that model, Dirichlet reflection at both walls gives the standing waves
\begin{equation}\begin{aligned} F_n^{\mathrm{st}}(t,r)&=\mathcal N_n e^{-i\nu_n t}\sin\left[\frac{n\pi\bigl(r_*(r)-r_*(r_b)\bigr)}{L_*}\right],\\ \nu_n&=\frac{n\pi}{L_*}, \end{aligned}\label{5.4}\end{equation}
for positive integers \(n\). The positive real normalization \(\mathcal N_n\) depends on the reduced-field convention and cancels from an emission-to-absorption ratio for a given mode. Frequencies in Eq. \eqref{5.4} are those of the potential-free radial model. The profiles \(F_n^{\mathrm{st}}\) describe the reduced radial wave, rather than the complete local four-dimensional field \(\Phi\). We use the reduced-mode coupling, without the \(1/r\) weight considered in Section \ref{sec3}. The actual Schwarzschild radial potential shifts the eigenfrequencies and profiles. For the spherical sector, \(V_0(r)=r_s(r-r_s)/r^4\), whose global exterior maximum is \(27/(256r_s^2)\) at \(r=4r_s/3\). The condition \(\sup_{[r_b,r_t]} V_0/\nu_n^2\ll1\) describes a regime in which the potential is small relative to the squared mode frequency. It is not an error estimate for the transition ratios, especially near amplitude zeros. Our results are for the reduced model, not the full four-dimensional cavity. A finite radial envelope, angular structure, and wall transmission would also have to be included when predicting absolute transition rates in a particular apparatus.

Writing \(v=t+r_*\) and using the retarded time \(u\) already defined in Eq. \eqref{2.9}, the standing wave has an exact decomposition within this reduced model,
\begin{equation} F_n^{\mathrm{st}}=\frac{\mathcal N_n}{2i}\left[e^{-i\nu_n r_*(r_b)}e^{-i\nu_n u}-e^{i\nu_n r_*(r_b)}e^{-i\nu_n v}\right]. \label{5.5} \end{equation}
The two terms have different phases along the same ingoing geodesic. The outgoing component exhibits the retarded-time behavior used in the thermal reference calculation, while the ingoing component involves the regular advanced-time phase. Their interference, together with the finite wall separation, need not preserve the extended outgoing-wave ratio. For a comparison at the same \(e\), \(\Omega\), and \(\nu_n\), we also consider the directionally selected profile \(F_n^{\mathrm{out}}=e^{-i\nu_n u}\). It is a reference wave sampled over the same radial interval and does not separately satisfy the reflecting-wall conditions.

The proper transit duration of an atom with specific Killing energy \(e\) follows directly from the ingoing geodesic equation,
\begin{equation} T_e=\tau_b-\tau_t=\int_{r_b}^{r_t}\frac{dr}{\sqrt{e^2-f(r)}}. \label{5.6} \end{equation}
Here, \(\tau_t\) and \(\tau_b\) are the proper times at the upper and lower walls. For release from rest at infinity, the particular Raychaudhuri solution in Eq. \eqref{2.16} provides the additional exact identity
\begin{equation} T_1=\frac{1}{\Theta_1(r_b)}-\frac{1}{\Theta_1(r_t)}=\frac{2}{3\sqrt{r_s}}\left(r_t^{3/2}-r_b^{3/2}\right). \label{5.7} \end{equation}
The equality supplies a geometric check on the interaction duration for that preparation. For a general \(e\), the shear prevents a corresponding formula involving only the endpoint values of \(1/\Theta_e\), and we use Eq. \eqref{5.6}.

We shift the proper-time origin to the entry event and write \(\tau_t=0\) and \(\tau_b=T_e\). The rectangular switching function is one throughout the open interval between these events and zero outside it. To compare this abrupt interaction with a smooth entrance and exit, we introduce a ramp duration \(\delta\tau=\eta T_e\), where \(0<\eta<1/2\). A flat-top profile with sine-squared ramps can be specified without ambiguity by
\begin{equation}\begin{aligned} \chi_\eta(\tau)&=S_\eta(\tau)S_\eta(T_e-\tau),\\ S_\eta(z)&=\sin^2\left[\frac{\pi}{2}\min\left\{1,\max\left\{0,\frac{z}{\eta T_e}\right\}\right\}\right]. \end{aligned}\label{5.8}\end{equation}
The coupling therefore rises from zero over the first \(\delta\tau\), stays constant in the middle, and falls to zero over the last \(\delta\tau\). The function and its first derivative are continuous at the joins and at the interaction endpoints. In particular, the rectangular window and the smooth profile describe different switching operations even when their entry and exit radii coincide.

\subsection{Exact transit and endpoint phases}

The proper time and both null phases at the walls can be obtained without integrating the transition amplitudes. Introduce \(d=1-e^2\) and use the radial velocity variable \(w=w_e(r)\). On the ingoing branch,
\begin{equation}\begin{aligned} r(w)&=\frac{r_s}{w^2+d},\\ \frac{d\tau}{dw}&=\frac{2r_s}{(w^2+d)^2},\\ \frac{dt}{dw}&=\frac{2r_se}{(e^2-w^2)(w^2+d)^2}. \end{aligned}\label{5.9}\end{equation}
The allowed interval has \(w>0\), \(w^2+d>0\), and \(w<e\) outside the horizon. Define real primitives \(I_d'(w)=(w^2+d)^{-1}\) and \(K_d'(w)=(w^2+d)^{-2}\). Explicit forms are
\begin{equation} I_d(w)=\begin{cases}\dfrac{\arctan(w/\sqrt d)}{\sqrt d},&d>0,\\ -1/w,&d=0,\\ \dfrac{1}{2h}\ln\dfrac{w-h}{w+h},&d<0,\quad h=\sqrt{-d},\end{cases}\label{5.10}\end{equation}
\begin{equation} K_d(w)=\begin{cases}\dfrac{w}{2d(w^2+d)}+\dfrac{I_d(w)}{2d},&d\ne0,\\ -1/(3w^3),&d=0.\end{cases}\label{5.11}\end{equation}
Differentiation verifies the primitives on each allowed branch. Writing \(w_b=w_e(r_b)\) and \(w_t=w_e(r_t)\), we obtain the remaining proper time and the elapsed transit time exactly,
\begin{equation}\begin{aligned} x_e(r)&=2r_s[K_d(e)-K_d(w_e(r))],\\ T_e&=2r_s[K_d(w_b)-K_d(w_t)]\\ &=x_t-x_b.\end{aligned}\label{5.12}\end{equation}
The \(d=0\) branch reproduces Eq. \eqref{5.7}. For finite release, \(w=0\) in the first branch also reproduces Eq. \eqref{3.8}. To obtain the coordinate time, let
\begin{equation}\begin{aligned} H_e(w)&=\frac{1}{2e}\ln\frac{e+w}{e-w},\\ Q_e(w)&=H_e(w)+I_d(w)+K_d(w).\end{aligned}\label{5.13}\end{equation}
The partial fraction identity
\begin{equation} \frac{1}{(1-z)z^2}=\frac{1}{1-z}+\frac{1}{z}+\frac{1}{z^2},\qquad z=w^2+d,\label{5.14}\end{equation}
then yields
\begin{equation}\begin{aligned} t(w)-t(w_t)&=2r_se[Q_e(w)-Q_e(w_t)],\\ \Delta t_e&=2r_se[Q_e(w_b)-Q_e(w_t)],\\ \Delta u_e&=\Delta t_e+L_*,\\ \Delta v_e&=\Delta t_e-L_*.\end{aligned}\label{5.15}\end{equation}
Here \(\Delta u_e\) and \(\Delta v_e\) are the elapsed retarded and advanced times from entry to exit. The two elapsed null times are positive since \(du/d\tau=(e-w)^{-1}\) and \(dv/d\tau=(e+w)^{-1}\). These identities determine all endpoint quantities in the response below by elementary functions of the wall radii and \(e\).

\subsection{Finite-window amplitudes in special functions}

For the remainder of the finite-window calculation, use \(s\in\{+1,-1\}\) to denote emission and absorption, respectively, and write \(\nu=\nu_n\). Let \(U(x)=u_e(x)-u_e(x_b)\) and \(V(x)=v_e(x)-v_e(x_b)\), with \(x_b\leq x\leq x_t\). In addition to Eq. \eqref{3.7}, the exact advanced-time derivative gives
\begin{equation}\begin{aligned} \frac{dv_e}{d\tau}&=\frac{1}{e+w_e},\\ v_e(x)&=v_{H,e}-\frac{x}{2e}-\frac{\kappa x^2}{8e^2}+\mathcal O_e(\kappa^2x^3).\end{aligned}\label{5.16}\end{equation}
Indeed, \(w_e[r_e(x)]=e-\kappa x+2e\kappa^2x^2+\mathcal O_e(\kappa^3x^3)\), so the advanced phase is regular at the horizon. In contrast, the retarded phase contains the logarithm. We approximate the regular parts of both phases by their secants between the exact endpoint values. Define
\begin{equation}\begin{aligned} \beta_u&=\frac{\Delta u_e-\kappa^{-1}\ln(x_t/x_b)}{T_e},\\ \beta_v&=\frac{\Delta v_e}{T_e},\\ \widetilde U(x)&=-\kappa^{-1}\ln(x/x_b)-\beta_u(x-x_b),\\ \widetilde V(x)&=-\beta_v(x-x_b).\end{aligned}\label{5.17}\end{equation}
The slopes have the near-horizon expansions
\begin{equation}\begin{aligned} \beta_u&=2e-\frac{\kappa(x_t+x_b)}{3}+\mathcal O_e(\kappa^2x_t^2),\\ \beta_v&=\frac{1}{2e}+\frac{\kappa(x_t+x_b)}{8e^2}+\mathcal O_e(\kappa^2x_t^2).\end{aligned}\label{5.18}\end{equation}
Unlike a truncation about the horizon alone, Eq. \eqref{5.17} retains the exact phase differences at both walls. In particular, \(\widetilde U(x_t)-\widetilde V(x_t)=-2L_*\), so the standing-wave combination retains its two Dirichlet zeros when \(\nu=\nu_n\).

Remove the common atomic phase \(e^{i\Omega\tau_H}\) and the respective field phases at the lower wall. The outgoing and ingoing integrals in this convention are
\begin{equation}\begin{aligned} J_s^u&=\int_{x_b}^{x_t}dx\,\chi_e(x)e^{-i\Omega x+is\nu U(x)},\\ J_s^v&=\int_{x_b}^{x_t}dx\,\chi_e(x)e^{-i\Omega x+is\nu V(x)}.\end{aligned}\label{5.19}\end{equation}
In Eq. \eqref{5.5}, \(u(x_b)+r_*(r_b)=v(x_b)-r_*(r_b)=t(x_b)\). Hence the two terms share the same field phase at the lower wall, which must be removed from both together. The standing-wave amplitude after removal of the same overall phases is \(-\mathcal N_n(J_s^u-J_s^v)/(2is)\). Thus the exact ratios within the reduced radial model are
\begin{equation}\begin{aligned} q_n^{\mathrm{out}}&=\frac{|J_+^u|^2}{|J_-^u|^2},\\ q_n^{\mathrm{st}}&=\frac{|J_+^u-J_+^v|^2}{|J_-^u-J_-^v|^2}.\end{aligned}\label{5.20}\end{equation}
We assume a nonzero absorption amplitude in each ratio. In particular, the interference term in the standing-mode probability is \(-2\operatorname{Re}(J_s^uJ_s^{v*})\) in the squared modulus of the difference. Dropping either null phase or independently discarding its constant phase would in general change the reflecting response.

To evaluate the approximated integrals analytically, define for \(0<l<h\), \(\operatorname{Re}p=1\), and real \(k\) the primitive difference
\begin{equation}\begin{aligned} \mathcal F_p(k;l,h)&=\int_l^h dx\,x^{p-1}e^{-ikx}\\ &=\frac{\gamma(p,ikh)-\gamma(p,ikl)}{(ik)^p},\quad k\ne0,\end{aligned}\label{5.21}\end{equation}
with principal complex powers and the continuous value \(\mathcal F_p(0;l,h)=(h^p-l^p)/p\). The positive real branch of \(x\) is used in the integrand. Differentiation of the incomplete gamma function with respect to the endpoint gives \(x^{p-1}e^{-ikx}\) for either sign of nonzero \(k\). Equivalently, the formula follows by introducing a positive Laplace regulator before taking its zero limit. The special case \(p=1\) reduces to the difference of two exponentials divided by \(ik\).

The rectangular switching gives \(\mathcal W_p^{\mathrm{rect}}(k)=\mathcal F_p(k;x_b,x_t)\). For the ramp profile of Eq. \eqref{5.8}, set \(\delta=\eta T_e\), \(l_1=x_b+\delta\), \(h_1=x_t-\delta\), and \(\omega_r=\pi/\delta\). In the remaining-time coordinate the two ramps are \([1-\cos(\omega_r(x-x_b))]/2\) and \([1-\cos(\omega_r(x-x_t))]/2\), with unit coupling in between. Define the auxiliary ramp integral
\begin{equation}\begin{aligned} \mathcal M_p(k;l,h;c)&=\frac{1}{2}\mathcal F_p(k;l,h)\\ &\quad-\frac{1}{4}\sum_{j=\pm1}e^{-ij\omega_r c}\\ &\qquad\times\mathcal F_p(k-j\omega_r;l,h).\end{aligned}\label{5.22}\end{equation}
The finite sum follows directly from the exponential representation of the cosine. It retains the phases associated with the two separate ramps. The complete smooth window gives
\begin{equation}\begin{aligned} \mathcal W_p^{\mathrm{ramp}}(k)&=\mathcal M_p(k;x_b,l_1;x_b)\\ &\quad+\mathcal F_p(k;l_1,h_1)\\ &\quad+\mathcal M_p(k;h_1,x_t;x_t).\end{aligned}\label{5.23}\end{equation}
There is no singularity when a shifted frequency vanishes because the continuous value of Eq. \eqref{5.21} applies. In the limit \(\delta\downarrow0\), the ramp integrals vanish in absolute value since their integrands have bounded modulus on the shrinking intervals. The middle term tends to the rectangular expression.

For either switching prescription let \(\mathcal W_p\) denote the corresponding window. With \(a=\nu/\kappa\), the approximated outgoing and ingoing amplitudes are
\begin{equation}\begin{aligned} \widetilde J_s^u&=x_b^{isa}e^{is\nu\beta_u x_b}\mathcal W_{1-isa}(\Omega+s\nu\beta_u),\\ \widetilde J_s^v&=e^{is\nu\beta_v x_b}\mathcal W_1(\Omega+s\nu\beta_v).\end{aligned}\label{5.24}\end{equation}
The same unit of proper time is understood in the complex powers of \(x_b\) and \(x\), so that the original logarithm has a dimensionless argument. The resulting closed forms for the two ratios are
\begin{equation}\begin{aligned} \widetilde q_n^{\mathrm{out}}&=\frac{|\widetilde J_+^u|^2}{|\widetilde J_-^u|^2},\\ \widetilde q_n^{\mathrm{st}}&=\frac{|\widetilde J_+^u-\widetilde J_+^v|^2}{|\widetilde J_-^u-\widetilde J_-^v|^2}.\end{aligned}\label{5.25}\end{equation}
For a rectangular window and replacement of \(\beta_u\) by \(2e\), the outgoing ratio reduces to Eq. \eqref{3.24}, which independently verifies its branch and frequency conventions. Equations \eqref{5.21}--\eqref{5.25} give the four finite-window responses using only elementary functions and incomplete gamma functions. They are exact for the phase approximations in Eq. \eqref{5.17}, not for arbitrary exact geodesic phases.

\subsection{Bounds on the phase and probability approximations}

The secant approximation permits an explicit absolute error estimate. Let \(R(x)=u_e(x)+\kappa^{-1}\ln(x/x_b)\) and define
\begin{equation}\begin{aligned} M_u&=\sup_{[x_b,x_t]}|R''(x)|,\\ M_v&=\sup_{[x_b,x_t]}|v_e''(x)|.\end{aligned}\label{5.26}\end{equation}
Both are finite for a fixed allowed interval. For a twice continuously differentiable function the difference from its linear interpolant is bounded in modulus by half the supremum of its second derivative times \((x-x_b)(x_t-x)\). Applying this interpolation remainder to each regular part gives
\begin{equation}\begin{aligned} |U(x)-\widetilde U(x)|&\leq\frac{M_u T_e^2}{8},\\ |V(x)-\widetilde V(x)|&\leq\frac{M_v T_e^2}{8}.\end{aligned}\label{5.27}\end{equation}
For fixed \(e>0\) near the horizon, the geodesic equation is analytic in \(x\), and the simple pole of \(du/dx\) is removed by differentiating the logarithm in \(R\). Thus the regular Taylor series may be differentiated on a sufficiently small interval. Equations \eqref{3.7} and \eqref{5.16} imply
\begin{equation}\begin{aligned} M_u&=\frac{2\kappa}{3}+\mathcal O_e(\kappa^2x_t),\\ M_v&=\frac{\kappa}{4e^2}+\mathcal O_e(\kappa^2x_t).\end{aligned}\label{5.28}\end{equation}
The small-interval regime has \(\kappa x_t\ll1\), \(\kappa x_t/e\ll1\), with fixed \(e\). The bounds in Eq. \eqref{5.27} themselves hold without these restrictions. For an elementary bound at any allowed wall positions, define \(\zeta(x)=-dw/dx=\kappa[r_s/r_e(x)]^2\) and \(h(x)=(e-w(x))/x=\int_0^1\zeta(zx)dz\). On \([0,x_t]\), \(h\geq m_h=\kappa(r_s/r_t)^2\). Differentiation gives \(\zeta'=-2\zeta w/r_e\) and \(\zeta''=6\zeta w^2/r_e^2+2\zeta^2/r_e\). Consequently \(|\zeta'|\leq Z_1=4e\kappa^2\) and \(|\zeta''|\leq Z_2=(24e^2+4)\kappa^3\). Write \(H(x)=(h(x)-\kappa)/x=\int_0^1h'(zx)dz\). The integral formulas give \(|h'|,|H|\leq Z_1/2\) and \(|H'|\leq Z_2/6\). Since \(R'=H/(\kappa h)\) and \(v_e''=-\zeta/(e+w)^2\), we find the explicit upper bounds
\begin{equation}\begin{aligned} M_u&\leq\frac{Z_2}{6\kappa m_h}+\frac{Z_1^2}{4\kappa m_h^2},\\ M_v&\leq\frac{\kappa}{(e+w_t)^2}.\end{aligned}\label{5.29}\end{equation}
These conservative estimates involve only the background and wall parameters and may be used in place of the suprema. Since \(|e^{i\alpha}-e^{i\beta}|\leq|\alpha-\beta|\) for real phases, define
\begin{equation}\begin{aligned} W_0&=\int_{x_b}^{x_t}dx\,\chi_e(x)\\ &=\begin{cases}T_e,&\mathrm{rect},\\ (1-\eta)T_e,&\mathrm{ramp},\end{cases}\\ \epsilon_u&=\nu W_0 M_uT_e^2/8,\\ \epsilon_v&=\nu W_0 M_vT_e^2/8.\end{aligned}\label{5.30}\end{equation}
It follows that \(|J_s^u-\widetilde J_s^u|\leq\epsilon_u\) and \(|J_s^v-\widetilde J_s^v|\leq\epsilon_v\) for either sign, independently of \(\Omega\). To bound the ratios define \(Z_s=J_s^u\) for the outgoing wave and \(Z_s=J_s^u-J_s^v\) for the reflecting wave, with corresponding approximations \(\widetilde Z_s\) and error bound \(\epsilon=\epsilon_u\) or \(\epsilon=\epsilon_u+\epsilon_v\). With \([z]_+=\max(0,z)\), the triangle inequality gives
\begin{equation}\begin{aligned} \frac{[|\widetilde Z_+|-\epsilon]_+^2}{(|\widetilde Z_-|+\epsilon)^2}&\leq q_n\\ &\leq\frac{(|\widetilde Z_+|+\epsilon)^2}{(|\widetilde Z_-|-\epsilon)^2},\end{aligned}\label{5.31}\end{equation}
provided \(|\widetilde Z_-|>\epsilon\). Relative accuracy for both transition probabilities requires \(\epsilon\ll|\widetilde Z_s|\) for both signs. In particular, a small phase error alone is insufficient near a zero of either amplitude or at very large gaps, where the amplitudes may be smaller than the absolute error estimate. The bounds concern the potential-free model and do not estimate the error from neglecting the radial potential.

\begin{figure}
\centering
\includegraphics[width=\columnwidth]{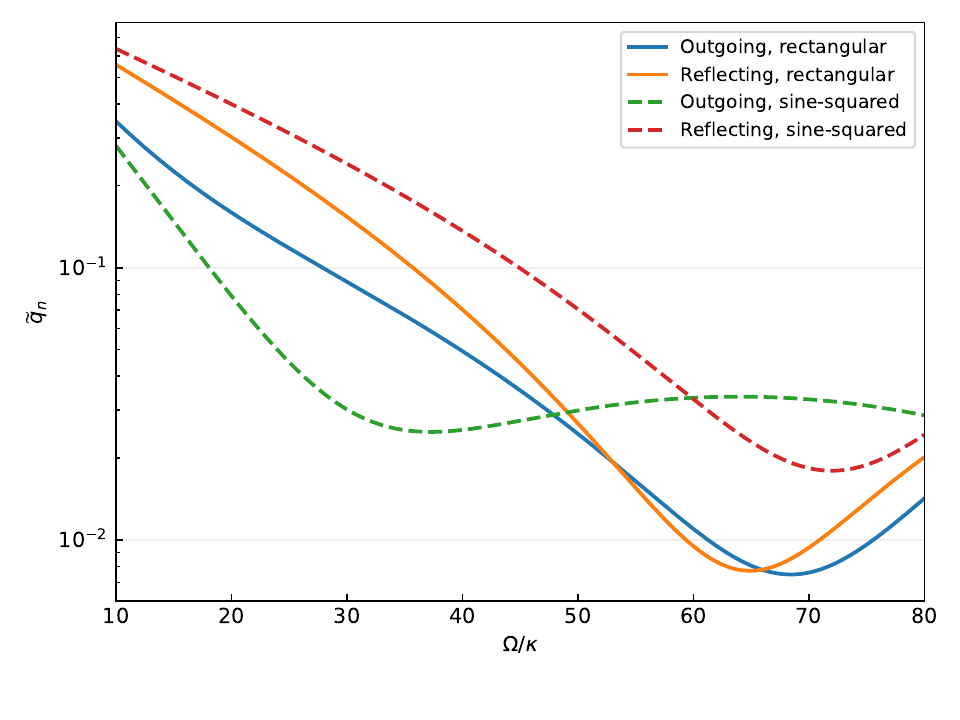}
\caption{Finite-cavity response for $n=1$. Phase-approximated fundamental-mode ratios for outgoing and reflecting profiles with rectangular and sine-squared switching. We use \(e=1\), \(r_b/r_s=1.02\), \(r_t/r_s=1.20\), and \(\eta=1/5\) for the ramps.}
\label{fig:finite-cavity-ratios}
\end{figure}

Figure \ref{fig:finite-cavity-ratios} illustrates the closed forms in Eq. \eqref{5.25} over \(10\leq\Omega/\kappa\leq80\). The rectangular curves decrease toward minima near \(\Omega/\kappa=65\) before rising, whereas the outgoing ramp curve reaches a minimum at a smaller gap and varies more weakly thereafter. The reflecting ramp curve has its minimum at a larger gap than the outgoing ramp curve. All four displayed ratios lie well above the off-scale Boltzmann reference \(\exp(-2\pi\nu_1/\kappa)\simeq1.241\times10^{-7}\). The relative ordering of the curves changes with the gap, so neither smoothing the coupling nor introducing reflection produces a uniform reduction of the ratio. These curves evaluate the phase approximation rather than the exact integrals. The accuracy of the inferred ratios must be assessed using Eq. \eqref{5.31}, and the extended outgoing reference in Eq. \eqref{3.16} requires its own large-gap hierarchy.

\subsection{Large-gap limits at fixed exterior walls}

We next derive an independent asymptotic result using the exact orbit, with no expansion of the null phases. Fix \(e\), the two exterior walls, \(\nu_n>0\), and the switching prescription, including \(\eta\) when present. Take \(\Omega\) to infinity with all these quantities held fixed. Use the elapsed proper time \(\tau\in[0,T_e]\) and let the unit-normalized field factors be
\begin{equation}\begin{aligned} f_s^{\mathrm{out}}(\tau)&=e^{is\nu u_e(\tau)},\\ f_s^{\mathrm{st}}(\tau)&=e^{is\nu t_e(\tau)}\sin(n\pi y(\tau)),\\ y(\tau)&=\frac{r_*(r(\tau))-r_*(r_b)}{L_*}.\end{aligned}\label{5.32}\end{equation}
Here \(y(0)=1\), \(y(T_e)=0\). Values at the ramp joins follow from the unique \(w\) satisfying \(2r_s[K_d(w)-K_d(w_t)]=\tau\), together with Eq. \eqref{5.15}. For \(e=1\), the inverse is elementary, \(r(\tau)=[r_t^{3/2}-3\sqrt{r_s}\tau/2]^{2/3}\). The transition integrals in this convention are \(\mathcal J_s=\int_0^{T_e}d\tau\,g_s(\tau)e^{i\Omega\tau}\), where \(g_s=\chi f_s\). Their ratios are unchanged by the overall phases used above. Since \(r_b>r_s\) and \(w_e>0\) throughout the interval, \(f_s\) is smooth with bounded derivatives of every fixed order. Extend \(g_s\) by zero outside the interval and denote by \(\mathcal B\) the set of endpoints and ramp joins. Write the derivative jump with the convention
\begin{equation} [g_s^{(j)}]_c=g_s^{(j)}(c^-)-g_s^{(j)}(c^+).\label{5.33}\end{equation}
Repeated integration by parts on each smooth interval gives, for integer \(K\geq1\),
\begin{equation}\begin{aligned} \mathcal J_s&=\sum_{j=0}^{K-1}\frac{(-1)^j}{(i\Omega)^{j+1}}\sum_{c\in\mathcal B}e^{i\Omega c}[g_s^{(j)}]_c\\ &\quad+\frac{(-1)^K}{(i\Omega)^K}\sum_{I}\int_I d\tau\,e^{i\Omega\tau}g_s^{(K)}(\tau).\end{aligned}\label{5.34}\end{equation}
The sum over \(I\) includes each smooth open interval between consecutive breakpoints. The remainder is bounded by \(\Omega^{-K}\sum_I\int_I |g_s^{(K)}|d\tau\). If the first nonzero jumps are of order \(j\), taking \(K=j+2\) bounds the error after the leading term by a constant times \(\Omega^{-j-2}\). The constants depend on the fixed geometry, mode, and switching; the expansion is not uniform as the lower wall approaches the horizon or the ramp duration tends to zero.

For the rectangular outgoing wave the first jumps occur at order zero. Equation \eqref{5.34} gives
\begin{equation}\begin{aligned} \mathcal J_s^{\mathrm{out,rect}}&=\frac{e^{i\Omega T_e+is\nu u_b}-e^{is\nu u_t}}{i\Omega}\\ &\quad+\mathcal O(\Omega^{-2}),\end{aligned}\label{5.35}\end{equation}
where \(u_t=u_e(0)\) and \(u_b=u_e(T_e)\). Taking squared moduli and defining \(A=\Omega T_e\), \(B_u=\nu\Delta u_e\) yields
\begin{equation} q_n^{\mathrm{out,rect}}=\frac{1-\cos(A+B_u)}{1-\cos(A-B_u)}+\mathcal O(\Omega^{-1}).\label{5.36}\end{equation}
The error in the ratio is uniform on sequences for which \(1-\cos(A-B_u)\) has a fixed positive lower bound. The leading ratio minus unity is \(2\sin A\sin B_u/[1-\cos(A-B_u)]\). If \(\sin B_u\ne0\), the leading ratio is greater or less than unity on different open intervals of \(A\) modulo \(2\pi\), away from absorption zeros. These intervals recur at arbitrarily large gaps. Even when \(B_u\) is an integer multiple of \(\pi\), one can choose an integer parity of \(k\) such that \(A=k\pi\) has nonzero leading absorption and equal leading probabilities. In all cases there is a sequence of arbitrarily large gaps on which \(q_n^{\mathrm{out,rect}}\) tends to one, rather than to the strictly smaller Schwarzschild Boltzmann factor. For generic \(B_u\), the ratio has no limit.

For the rectangular reflecting wave, the Dirichlet zeros remove the order-zero jumps. The first derivatives of the sine profile at entry and exit are \(-(-1)^n b_t\) and \(-b_b\), respectively, where
\begin{equation} b_t=\frac{\nu w_t}{f(r_t)},\qquad b_b=\frac{\nu w_b}{f(r_b)}.\label{5.37}\end{equation}
This follows from \(dy/d\tau=-w_e/(L_*f)\). The field phase multiplies these derivatives, since the term obtained by differentiating that phase vanishes at a node. With \(t_t=t_e(0)\), \(t_b=t_e(T_e)\), we obtain
\begin{equation}\begin{aligned} \mathcal J_s^{\mathrm{st,rect}}&=\frac{b_b e^{i\Omega T_e+is\nu t_b}-(-1)^n b_t e^{is\nu t_t}}{(i\Omega)^2}\\ &\quad+\mathcal O(\Omega^{-3}).\end{aligned}\label{5.38}\end{equation}
Consequently, with \(B_t=\nu\Delta t_e\),
\begin{equation}\begin{aligned} q_n^{\mathrm{st,rect}}&=\frac{b_b^2+b_t^2-2(-1)^n b_b b_t\cos(A+B_t)}{b_b^2+b_t^2-2(-1)^n b_b b_t\cos(A-B_t)}\\ &\quad+\mathcal O(\Omega^{-1}).\end{aligned}\label{5.39}\end{equation}
Here \(b_b>b_t>0\), since \(w_e\) increases and \(f\) decreases during infall. Thus the leading denominator is bounded below by \((b_b-b_t)^2\) at every gap and the ratio error is uniform at fixed parameters. When \(\sin B_t\ne0\), both signs of the leading deviation from unity occur. When \(\sin B_t=0\), the ratio tends to unity. In either case \(A=k\pi\) gives a sequence tending to unity and excludes a thermal large-gap limit at fixed exterior walls.

\begin{figure}
\centering
\includegraphics[width=\columnwidth]{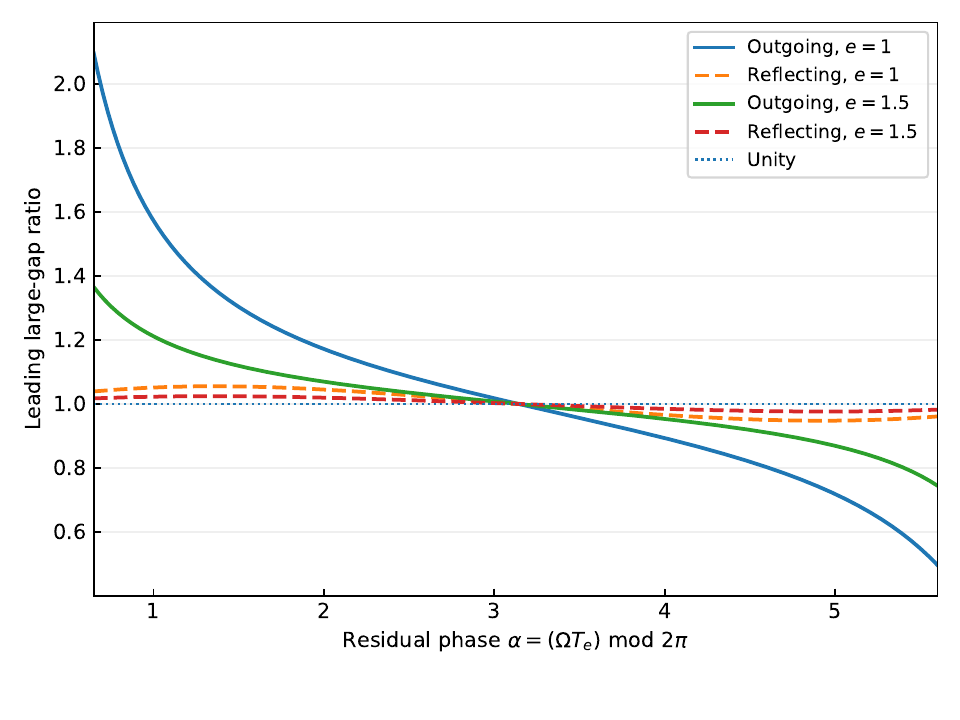}
\caption{Fixed exterior walls for $n=1$. Leading large-gap ratios for rectangular switching of the fundamental mode versus residual phase \(\alpha=(\Omega T_e)\bmod 2\pi\), with \(e=1,3/2\), \(r_b/r_s=1.02\), and \(r_t/r_s=1.20\).}
\label{fig:fixed-wall-asymptotics}
\end{figure}

Figure \ref{fig:fixed-wall-asymptotics} compares the leading terms in Eqs. \eqref{5.36} and \eqref{5.39} on the pole-free interval \(0.65\leq\alpha\leq5.60\). Each point represents the limiting ratio along gaps \(\Omega=(2\pi k+\alpha)/T_e\) as the integer \(k\) tends to infinity at fixed preparation and walls. For the chosen parameters the outgoing curves vary more strongly than the reflecting curves, and all four pass through unity at \(\alpha=\pi\). The ratios exceed unity on one side of this crossing and fall below unity on the other. Their phase dependence demonstrates the absence of a unique large-gap limit for these examples, while the Boltzmann reference lies far below the displayed range. The restricted phase interval excludes outgoing absorption zeros and does not imply their absence over a full period.

The sine-squared ramps remove the order-zero and order-one jumps for both field profiles. Write \(h_r=\pi^2/(2\delta^2)\). At \(0,\delta,T_e-\delta,T_e\), the jumps in the second derivative of the switching function are \(-h_r,-h_r,h_r,h_r\), respectively. Since \(\chi\) and \(\chi'\) are continuous, the jumps of \(g_s''\) equal these coefficients times the field factor. Define
\begin{equation}\begin{aligned} L_s[f]&=e^{i\Omega T_e}f_s(T_e)-f_s(0)\\ &\quad+e^{i\Omega(T_e-\delta)}f_s(T_e-\delta)\\ &\quad-e^{i\Omega\delta}f_s(\delta).\end{aligned}\label{5.40}\end{equation}
The leading smooth-window response is then
\begin{equation}\begin{aligned} \mathcal J_s^{\mathrm{ramp}}&=\frac{h_r}{(i\Omega)^3}L_s[f]+\mathcal O(\Omega^{-4}),\\ q_n^{\mathrm{ramp}}&=\frac{|L_+[f]|^2}{|L_-[f]|^2}+\mathcal O(\Omega^{-1}).\end{aligned}\label{5.41}\end{equation}
The ratio approximation requires the leading absorption factor to stay bounded away from zero. For the reflecting wave the first two terms in Eq. \eqref{5.40} vanish exactly and the two interior ramp joins determine the leading response. If both joins coincide with standing-wave nodes, or if the leading terms cancel, higher derivative jumps in Eq. \eqref{5.34} are required. The ramp therefore suppresses the absolute transition probabilities but does not impose a thermal weight on the remaining interference terms. For generic nonvanishing leading coefficients the probabilities scale as \(\Omega^{-2}\) for the rectangular outgoing wave, \(\Omega^{-4}\) for the rectangular reflecting wave, and \(\Omega^{-6}\) for either ramp profile, with oscillatory coefficients specified in Eqs. \eqref{5.35}, \eqref{5.38}, and \eqref{5.41}. More precisely, the reduced probabilities \(|\mathcal J_s|^2\) have the leading squared moduli of those displayed terms and absolute remainders of orders \(\Omega^{-3}\), \(\Omega^{-5}\), and \(\Omega^{-7}\), respectively. These results do not require the phases to be linear near the horizon.

The fixed-wall asymptotics and the extended response of Eq. \eqref{3.16} describe different limiting procedures. The latter isolates a logarithmic endpoint at the horizon, whereas the former retains finite exterior endpoints or interior switching joins. The explicit rectangular ratios establish that a large atomic gap alone cannot enforce horizon detailed balance. The smooth-window expressions retain further phase dependence even when the leading rectangular boundary terms are absent.

A more general exclusion of the thermal limit follows from the conjugate field factors \(g_-=g_+^*\) for real switching. Let \(j_0\) be the lowest order with a nonzero derivative jump and define \(a_c=[g_+^{(j_0)}]_c\). The two leading finite sums are
\begin{equation}\begin{aligned} L_+(\Omega)&=\sum_{c\in\mathcal B}a_c e^{i\Omega c},\\ L_-(\Omega)&=\sum_{c\in\mathcal B}a_c^* e^{i\Omega c}.\end{aligned}\label{5.42}\end{equation}
There is a finite \(j_0\) for each of the four profiles. For a reflecting wave with sine-squared switching and both ramp joins at nodes, the third derivative at an exterior endpoint is nonzero because the switching vanishes quadratically and the standing-wave profile has a simple zero. For all other cases the first nonzero jumps have already been identified. Distinct breakpoints give vanishing mean cross terms, since the integral of \(e^{i\Omega(c-c')}\) over a growing frequency interval divided by its length tends to zero for \(c\ne c'\). Hence
\begin{equation}\begin{aligned} \lim_{X\to\infty}\frac{1}{X}\int_0^X d\Omega\,|L_+(\Omega)|^2&=\sum_c|a_c|^2,\\ \lim_{X\to\infty}\frac{1}{X}\int_0^X d\Omega\,|L_-(\Omega)|^2&=\sum_c|a_c|^2>0.\end{aligned}\label{5.43}\end{equation}
Suppose the exact ratio tends to a finite constant \(q_\infty\) as \(\Omega\) grows on its domain of definition. The scaled squared amplitudes \(\Omega^{2j_0+2}|\mathcal J_s|^2\) are bounded and differ from \(|L_s|^2\) by \(\mathcal O(\Omega^{-1})\). Therefore \(|L_+|^2-q_\infty|L_-|^2\) tends to zero. Isolated absorption zeros do not change its frequency average, since a nonzero finite-window field has an entire Fourier transform which is not identically zero. Taking the average and using Eq. \eqref{5.43} forces
\begin{equation} q_\infty=1.\label{5.44}\end{equation}
Any finite constant large-gap limit for these fixed exterior cavities must thus equal unity, regardless of whether the mode is outgoing or reflecting and whether the coupling is abrupt or has sine-squared ramps. Since \(\exp(-2\pi\nu_n/\kappa)<1\) for every positive \(\nu_n\), none of these four profiles admits that thermal limit. The argument does not assert convergence to unity, as the explicit rectangular expressions demonstrate. It also does not apply to simultaneous limits in which the walls, mode frequency, or switching duration vary with the gap.

\subsection{Entropy coefficient and output energy}

We quantify the departure from the horizon Boltzmann factor by the dimensionless quantity (\(m\in\{\mathrm{out},\mathrm{st}\}\))
\begin{equation} D_n^{(m)}=\ln q_n^{(m)}+\frac{2\pi\nu_n}{\kappa}. \label{5.45} \end{equation}
A vanishing value is equivalent to the thermal rate ratio at that frequency. A positive value means that emission is enhanced relative to absorption when compared with the extended thermal exponential, although it does not by itself imply that emission is more probable than absorption. A ratio at least as large as unity removes the normalizable stationary solution of the lossless master equation, and the near-steady entropy coefficient used below ceases to apply without additional dissipative physics. The large-gap rectangular results show that this possibility is not excluded by increasing the atomic gap.

The occupation statistics derived in Section \ref{sec3} provide a finite incremental entropy coefficient when the rate ratio lies strictly between zero and one and the photon-number distribution remains near the stationary family. The endpoint \(q_n=0\) instead describes a stationary vacuum with a divergent one-sided entropy slope. For a positive ratio strictly below unity the incremental entropy coefficient becomes
\begin{equation} \frac{dS_n}{dE_n}\simeq-\frac{k_B\ln q_n}{\hbar\nu_n}=\frac{1}{T_H}-\frac{k_BD_n}{\hbar\nu_n}. \label{5.46} \end{equation}
The difference from \(1/T_H\) is therefore not an independent assumption about thermality. It follows from the transition ratio. Inserting Eq. \eqref{5.25} in the near-steady entropy law gives an explicit special-function expression through the dimensionless coefficient
\begin{equation} \widetilde{\mathcal C}_n=T_H\left(\frac{dS_n}{dE_n}\right)_{\!\rm approx}\simeq-\frac{\kappa}{2\pi\nu_n}\ln\widetilde q_n.\label{5.47}\end{equation}
The thermal value is unity. For a rigorous propagation of the phase-approximation error, let \(q_{\rm lo}\) and \(q_{\rm hi}\) be the two bounds in Eq. \eqref{5.31}. If \(0<q_{\rm lo}\leq q_{\rm hi}<1\), the exact ratio lies in the normalizable stationary regime, and the normalized coefficient of the first-order entropy variation lies between \(-\kappa\ln q_{\rm hi}/(2\pi\nu_n)\) and \(-\kappa\ln q_{\rm lo}/(2\pi\nu_n)\). These bounds concern the coefficient of the near-stationary law, not the separate error in neglecting the relative-entropy derivative in Eq. \eqref{3.28}. If the bounds include unity or zero, the approximation alone need not establish the applicability of that law.

\begin{figure}
\centering
\includegraphics[width=\columnwidth]{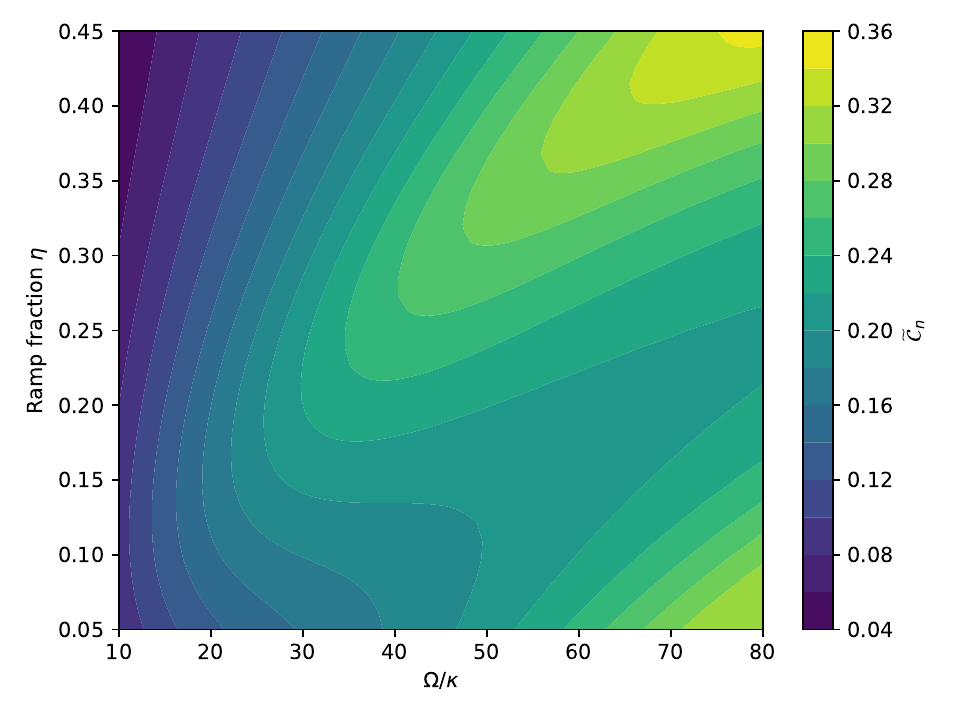}
\caption{Normalized entropy coefficient for outgoing ramp for $n=1$. Normalized near-steady entropy coefficient \(\widetilde{\mathcal C}_1\) for the outgoing fundamental mode as a function of \(\Omega/\kappa\) and \(\eta\), with \(e=1\), \(r_b/r_s=1.02\), and \(r_t/r_s=1.20\).}
\label{fig:entropy-coefficient}
\end{figure}

Figure \ref{fig:entropy-coefficient} illustrates Eq. \eqref{5.47} for sine-squared switching. The coefficient increases from small values at low gaps and exhibits a dependence on the ramp fraction that becomes more pronounced at larger gaps. For example, at the upper end of the plotted gap range, the coefficient is larger near the smallest and largest ramp fractions than at intermediate values. The displayed coefficient remains below the thermal value of unity, with values of order \(0.04\) to \(0.35\). The contour represents the phase-approximated ratio with \(0<\widetilde q_1<1\) at the sampled points. It does not establish that the exact ratio satisfies the stationary-state condition everywhere, since that inference requires the bounds in Eq. \eqref{5.31} to remain strictly between zero and unity. The coefficient describes a near-stationary internal field entropy variation rather than an escaping entropy flux.

For an ensemble of weakly populated selected modes whose small occupation increments satisfy the near-steady approximation of Eq. \eqref{3.29}, we may write
\begin{equation}\begin{aligned} \dot S_{\mathrm{HBAR}}^{\mathrm{gen}}-\frac{P_{\gamma}^{\mathrm{gen}}}{T_H}&\simeq-k_B\sum_n\dot{\bar n}_nD_n,\\ P_{\gamma}^{\mathrm{gen}}&=\sum_n\hbar\nu_n\dot{\bar n}_n. \end{aligned}\label{5.48}\end{equation}
The superscript \(\mathrm{gen}\) specifies energy generated in the selected cavity modes. These quantities describe transient field changes and do not automatically represent radiation received at infinity. At exact stationarity of the lossless master equation in Section \ref{sec3}, the mode occupations and their entropies are constant. A nonzero steady escaping flux requires an open-system description, and its entropy cannot be obtained merely by replacing the generated power in Eq. \eqref{5.48} with a detector's power reading.

For completeness, consider a weak output port that removes photons from mode \(n\) into an external vacuum channel at rate \(\lambda_n\) per photon. Define \(A_n=\mathcal R P_{\mathrm{em},n}\) and \(B_n=\mathcal R P_{\mathrm{abs},n}\) using the same dilute, uncorrelated atomic injection as in Section \ref{sec3}. If the port does not appreciably alter the cavity eigenfunctions or the atomic transition amplitudes, the photon-number probabilities \(p_{m|n}\) obey
\begin{equation}\begin{aligned} \frac{dp_{m|n}}{dt}&=A_n\left[mp_{m-1|n}-(m+1)p_{m|n}\right]\\ &+(B_n+\lambda_n)\left[(m+1)p_{m+1|n}-mp_{m|n}\right]. \end{aligned}\label{5.49}\end{equation}
Here, \(m\) denotes the photon number, and \(p_{-1|n}=0\). The port is represented as a Markovian vacuum-loss channel. Equation \eqref{5.49} neglects non-Markovian reflection, leakage-induced shifts of the mode spectrum, and changes in atomic transit statistics. The mean occupation consequently satisfies
\begin{equation} \frac{d\bar n_n}{dt}=A_n-\left(B_n+\lambda_n-A_n\right)\bar n_n. \label{5.50} \end{equation}
A normalizable stationary state exists provided \(A_n<B_n+\lambda_n\). In that state the effective photon-number ratio, mean occupation, and escaping Killing-energy flux are
\begin{equation}\begin{aligned} q_n^{\mathrm{open}}&=\frac{A_n}{B_n+\lambda_n},\\ \bar n_n^{\mathrm{ss,open}}&=\frac{A_n}{B_n+\lambda_n-A_n},\\ P_{\gamma,n}^{\mathrm{esc}}&=\hbar\nu_n\lambda_n\bar n_n^{\mathrm{ss,open}}. \end{aligned}\label{5.51}\end{equation}
The last equality also assumes an ideal stationary output path with no mode conversion or absorption between the port and infinity. Although a small \(\lambda_n\) permits the closed-mode rate ratio to remain a useful approximation, the open-system occupation ratio is not identical to \(q_n=A_n/B_n\). For \(\lambda_n/B_n\ll1\), with \(B_n>0\), it is
\begin{equation} q_n^{\mathrm{open}}=q_n\left[1-\frac{\lambda_n}{B_n}+\mathcal{O}\left(\frac{\lambda_n^2}{B_n^2}\right)\right]. \label{5.52} \end{equation}
The leading alteration of the stationary occupation can still be appreciable when \(B_n-A_n\) is small. Moreover, the internal field entropy is constant at open-system stationarity despite the positive escaping energy flux in Eq. \eqref{5.51}. An output-field entropy rate requires the state and correlations of the propagating radiation, not only the internal photon-number ratio.

The horizon-area comparison from Section \ref{sec4} remains governed by global Killing-energy conservation. For a weak process with a well-defined instantaneous exterior-energy account, it can be expressed as
\begin{equation} P_H=P_{\mathrm{in}}+\dot W_{\mathrm{ext}}-P_{\gamma,\infty}-P_{\mathrm{other},\infty}-\dot E_{\mathrm{store}}. \label{5.53} \end{equation}
Here, \(P_H\) is the energy rate entering the black hole, \(P_{\gamma,\infty}\) is the actual escaping selected-photon power, and \(E_{\mathrm{store}}\) includes the energy remaining in the apparatus and other exterior degrees of freedom. The stationary-wall and time-dependent switching mechanisms can exchange Killing energy with the atoms and field, so \(\dot W_{\mathrm{ext}}\) cannot generally be omitted. The area response depends on \(P_H\), not directly on the excitation and emission counts inside a reflecting cavity. Under the equal-input and equal-work comparison of Section \ref{sec4}, an escaping photon flux can reduce the horizon's area gain relative to the corresponding reference process. The identification of its entropy with the area difference additionally requires the near-thermal output statistics and the entropy-transfer assumptions used in Eq. \eqref{4.19}.

The finite-cavity response separates the logarithmic horizon phase from the regular ingoing phase, and the switching-induced boundary terms from the effects of reflecting modes. The special-function expressions describe finite interactions with explicit amplitude and ratio error bounds, while the exact fixed-wall asymptotics can use the monotone geodesic parametrization at the ramp joins. The independent fixed-wall large-gap result shows that a thermal rate ratio cannot arise as a constant limit for the two mode profiles and the two switching prescriptions considered here. These statements apply to test atoms, weak atom--field coupling, a fixed Schwarzschild metric, and the specified potential-free scalar modes. The omitted radial potential and physical wall response are separate limitations. The port model requires vacuum loss and negligible changes in the mode functions, while the horizon-area comparison requires weak perturbations between stationary states.

\section{Conclusions}
\label{sec6}
The Schwarzschild radial-congruence calculation separates the focusing of freely falling atoms from the logarithmic phase of outgoing radiation. Although the horizon expansion depends on the atomic Killing energy and vanishes at \(e=1/2\), the outgoing phase retains the surface-gravity coefficient for every fixed positive \(e\). Timelike Raychaudhuri dynamics therefore supply a geometric characterization of atomic infall, not a replacement for the quantum-optical transition calculation or a universal temperature defined by atomic expansion.

The extended outgoing-wave model retains its leading Boltzmann factor across the release preparations, while its first inverse-gap correction depends on the radial amplitude sampled by the atom. Within the stated potential-free scalar model, the local \(r_s/r\) weighting cancels the correction obtained with constant radial amplitude. For finite cavities, special-function expressions incorporate both null phases and both switching prescriptions, with absolute amplitude bounds and conditional ratio bounds. At fixed exterior walls, the exact large-gap asymptotics show that the rectangular outgoing and reflecting responses retain oscillatory boundary contributions. Sine-squared switching replaces them by terms determined by higher derivatives at the endpoints and ramp joins. For all four profiles, any finite constant large-gap limit of the emission-to-absorption ratio must equal unity rather than the horizon Boltzmann factor. Thus increasing the gap alone cannot recover thermal detailed balance.

The null-congruence area calculation identifies escaping radiation with a reduced horizon-area gain relative to an otherwise equivalent infall, under the specified Killing-energy balance. A cavity's internal transition statistics do not by themselves determine the entropy carried through its output port. Consequently, the HBAR entropy--area identification remains conditional on the output state, the entropy transfer, and the validity of the near-thermal regime. The finite-cavity results apply to the reduced radial model, and the phase-error bounds do not account for the omitted Schwarzschild scattering potential.

Future work should incorporate potential-dependent radial eigenfunctions and partially transmitting walls, then compute the output state's correlations and entropy flux together with the energetic cost of switching. Extending this calculation to nonradial atomic motion and weakly time-dependent horizons would further test which results depend on the radial Schwarzschild setting.

\acknowledgments
R. P. would like to acknowledge networking support of the COST Actions CA22113 - Fundamental challenges in theoretical physics (THEORY-CHALLENGES), CA23130 - Bridging high and low energies in search of quantum gravity (BridgeQG), CA23115 - Relativistic Quantum Information (RQI) , CA24139 - Superfluid Condensates in Astrophysics and Laboratory Experiments, and CA24149 - Extreme Plasma Network for Advanced Discovery (EXPAND), which are all funded by COST (European Cooperation in Science and Technology). R. P. also like to thank SCOAP$^3$ (Switzerland) for their support.

\bibliography{ref}

\end{document}